\documentclass[sigconf, nonacm]{acmart}

\usepackage{pvldb}

\usepackage{amsthm}
\usepackage{capt-of}
\usepackage{xcolor}
\usepackage{array}
\usepackage{tabularx}
\usepackage{xurl}
\newtheorem{proposition}{Proposition}
\newtheorem{corollary}{Corollary}
\newtheorem{theorem}{Theorem}
\newtheorem{lemma}{Lemma}
\newtheorem{example}{Example}

\newif\ifextended
\extendedtrue
\makeatletter
\newcommand\apx@name[1]{\def\@tempa{#1}\def\@tempb{Appendix}\ifx\@tempa\@tempb App.\else #1\fi}
\DeclareRobustCommand\apx[2][Appendix]{\ifextended #1~\ref{#2}\else\cite[\apx@name{#1}~\ref*{#2}]{perlitz2026slim}\fi}
\DeclareRobustCommand\apxp[2][Appendix]{\ifextended (#1~\ref{#2})\else\cite[\apx@name{#1}~\ref*{#2}]{perlitz2026slim}\fi}
\newcommand\appendixstart{\ifextended\else
  \clearpage
  \AddToHook{shipout/before}{\DiscardShipoutBox}%
  \AddToHookWithArguments{label}{\begingroup\let\protect\@unexpandable@protect
    \edef\reserved@a{\endgroup\immediate\write\@auxout{\string\newlabel{##1}{{\@currentlabel}{}{}{}{}}}}\reserved@a}%
  \def\cite{\@ifnextchar[{\apx@citeopt}{\@gobble}}\def\apx@citeopt[##1]{\@ifnextchar[{\apx@citeopt}{\@gobble}}%
\fi}
\makeatother

\hypersetup{pdfpublisher={arXiv}}
\begin{document}
\title{SLIM: Synthesizing Bespoke Streaming Jobs under Guarded Invariants}

\author{Yotam Perlitz}
\affiliation{%
  \institution{IBM SIL}
  \country{Switzerland}
}
\email{y.perlitz@ibm.com}
\author{Corey Lammie}
\affiliation{%
  \institution{IBM SIL}
  \country{Switzerland}
}
\email{corey.lammie@ibm.com}
\author{Andrea Giovannini}
\affiliation{%
  \institution{IBM SIL}
  \country{Switzerland}
}
\email{AGV@zurich.ibm.com}

\begin{abstract}
Continuous queries run for months, yet stream processors plan each one once, before any data arrive. 
The plan must therefore retain state for any possible input, using a general-purpose keyed state backend behind generic operators. 
A job specialized to one query and the invariants of its data, such as unique keys or bounded out-of-order arrival, could keep far less state and run faster operators specialized for it. 
Yet such jobs have been too costly to build, one query at a time.
We present SLIM, a synthesis pipeline in which an LLM agent writes such specialized jobs, which use an order of magnitude less CPU than the original plans. Its key idea is to ground the agent in lower bounds on the state an exact job must keep under the data's invariants: each of five stages produces one object of this analysis, and an orchestrator outside the agent's control checks every one. Each invariant is a contract the user accepts, like the watermark delay that already lets stream processors free window state. The job checks it on every record and sets aside and reports any record that breaks it, so its answer is exact on the admitted input. It was exact on the admitted input on every fault-injected stream, each breaking an invariant of the data, with no false alarm. Each job is an ordinary program on an unmodified stream processor.
On the 15 stateful Nexmark queries, SLIM's jobs use 25$\times$ less CPU than stock Apache Flink in geometric mean, from state reduction and operator specialization together, and 7.8$\times$ less on the seven stateless ones; on a real NYC taxi trace, they use 49--56$\times$ less CPU on join queries. Code, prompts, the generated jobs and all measurements are available at \url{https://github.com/IBM-Labs/slim}.
\end{abstract}

\maketitle
\pdfinfo{/Author (Yotam Perlitz, Corey Lammie, Andrea Giovannini)}

\pagestyle{plain}

\begin{figure}[t]
\centering
\includegraphics[width=\columnwidth]{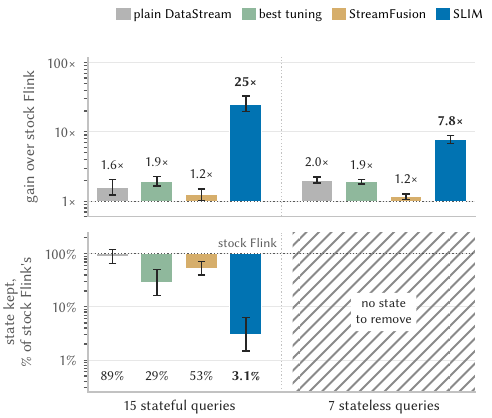}
\caption{SLIM's jobs use 25$\times$ less CPU than stock Flink on the stateful Nexmark queries and 7.8$\times$ less on the stateless ones, and keep 3.1\% of its state: the \emph{gain}, stock Flink's  Cores$\times$Time (CPU seconds) over the job's (top), and the checkpointed state kept at 150\,M events as a share of stock Flink's (bottom; on most windowed queries the best tuning is the in-memory backend, whose checkpoint omits ForSt's overhead but holds the same plan's state), for the plain DataStream translation, the fastest tuning that passes the acceptance test (object reuse on the stateless queries), StreamFusion (a query it cannot run counts as stock Flink) and SLIM (both attempts). Bars: geometric means; error bars: one standard error of the geometric mean over queries (in log space).}
\label{fig:aggregate}
\end{figure}
\vspace{-0.8em}

\section{Introduction}
\label{sec:intro}

\begin{figure*}[t]
\centering
\includegraphics[width=\textwidth]{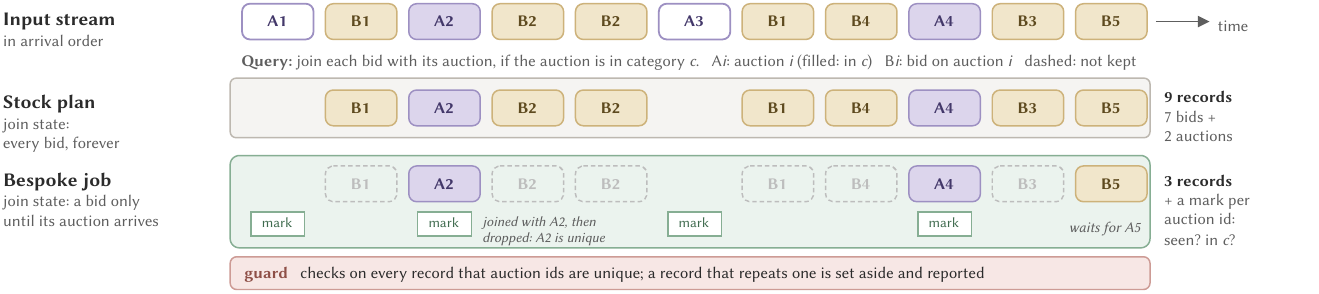}
\caption{One invariant lets a join keep a small part of the stock plan's state. The query joins bids with their auctions of category~$c$; each column is one input record, and the rows below show whether each job still keeps it at the end. If auction identifiers are unique, the bespoke job keeps, per auction identifier, only a mark of whether it was seen and in which category, the rows of category-$c$ auctions, and each bid only until its auction arrives.}
\label{fig:idea}
\end{figure*}

\paragraph{Stream Processors Pay a Generality Tax.}
A relational optimizer consults statistics gathered from the stored data and plans each query anew. A continuous query enjoys neither. A stream processor such as Apache Flink~\cite{carbone2017flink} compiles it once, from its SQL text and schema, before the first record arrives. 
It then executes that plan for months~\cite{mei2025flink2}. Unable to rule out any future input, the plan must keep the most general state. An unbounded join retains both of its inputs forever, in case a later record matches an earlier one. 
Its operators are generic too: built to serve any query over any data, they pay for flexibility the running query never uses. 
In the common log-structured merge (LSM) state backend, every record pays for both: each state access is serialized and looked up, and each operator processes generic rows. It is a \emph{generality tax}, as Wehrstein et al.~\cite{wehrstein2026bespokeolap} call the same overhead in database engines.

\paragraph{The Data Can Help.}
Most long-running queries, however, see data whose structure the plan never learns: identifiers that are unique, or records whose disorder stays bounded. Such properties are \emph{invariants}: they hold for the entire stream. Unlike statistics, which make a plan faster, invariants change what the query must store, because they rule out streams the plan must otherwise serve. In a join in which every record of one input has at most one partner, as a bid has one auction, that record can be dropped once its partner has arrived (Figure~\ref{fig:idea}); in an aggregate over keys that never recur, a closed key can be dropped. Which queries can gain from less state follows from what their plan does with it. A stateless query keeps nothing, a windowed one already bounds it, and a join or aggregate over unbounded keys keeps items forever (Section~\ref{sec:bound}).

\paragraph{Invariants Are Contracts.}
Stream processors already trade generality for state in this way. They track event time with a \emph{watermark}, the largest event time seen minus a delay the query declares, and treat a record behind it as late. That delay is an invariant: it lets Flink free a window's state and drop any record later than it. The trade is unavoidable: once an invariant fails, a job that kept less than the generic state no longer has what the exact answer needs (Corollary~\ref{cor:price}). A \emph{bespoke job}, written for one query and the invariants of its data, makes the trade explicit. Because an invariant observed in past data can fail, a \emph{correctness invariant}, one the answer depends on, is a contract. SLIM states it in the query's own terms, and the user accepts it before the job runs, as they accept a watermark delay by declaring it. The job then checks it on every record with a \emph{guard}. A record that breaks it never reaches the state but is set aside and reported, so the user can recompute what it affects or revise the contract. Just as a JIT compiler specializes code behind guards and deoptimizes when a guard fails~\cite{holzle1992deopt}, a bespoke job specializes the state it keeps behind guards; because the state it dropped cannot be rebuilt in place, it sets the violating record aside instead.

\paragraph{Why Bespoke Jobs Have Been Out of Reach.}
Queries are not run as bespoke jobs because each would need its own engineer. Prior systems use such properties, but only through rewrites fixed in advance, inside fixed operators: punctuations, k-constraints (bounds on how far apart related records arrive) and heralds let a stream processor drop state for properties declared to it~\cite{tucker2003punctuation,babu2004kconstraints,ding2011herald}, and Grizzly specializes compiled code to observed data behind guards~\cite{grulich2020grizzly}. Yet the state a query needs depends jointly on its invariants, selection predicates, projections and downstream aggregations. In the join of Figure~\ref{fig:idea}, uniqueness together with a category filter collapses each non-matching auction to a mark that it was seen, whereas in a windowed or running-maximum join, uniqueness together with bounded disorder folds closed auctions into a running aggregate. Exploiting such query-specific reductions requires a custom summary, a custom state layout, and the checkpointing, recovery and rescaling logic that the stream processor otherwise provides, all written and validated for that one query. Specialization would pay for itself many times over a query's lifetime, but nearly every query needs its own (Section~\ref{sec:overview}).

\paragraph{Naive LLM Agents Make Bespoke Jobs Cheap, but Not Safe.}
LLM coding agents now write specialized database engines at low cost~\cite{wehrstein2026bespokeolap,lao2026gendb,balasingam2026jetstream}. An agent asked in a single prompt writes fast bespoke jobs, but it alone decides which properties of the data to trust and what a violation does, and nothing outside the agent checks either. An agent that runs its own tests can even make apparent gains by weakening them~\cite{balasingam2026jetstream}. In our runs, three such jobs passed the agent's own tests yet silently lost records whenever the input paused. The engines these agents build specialize code for a workload, not the state a query keeps under properties that may fail. The core problem is therefore not code generation, but principled specialization: deciding what a query must keep given what its data guarantee, and staying exact when the guarantees fail.

\begin{figure*}[t]
\centering
\includegraphics[width=\textwidth]{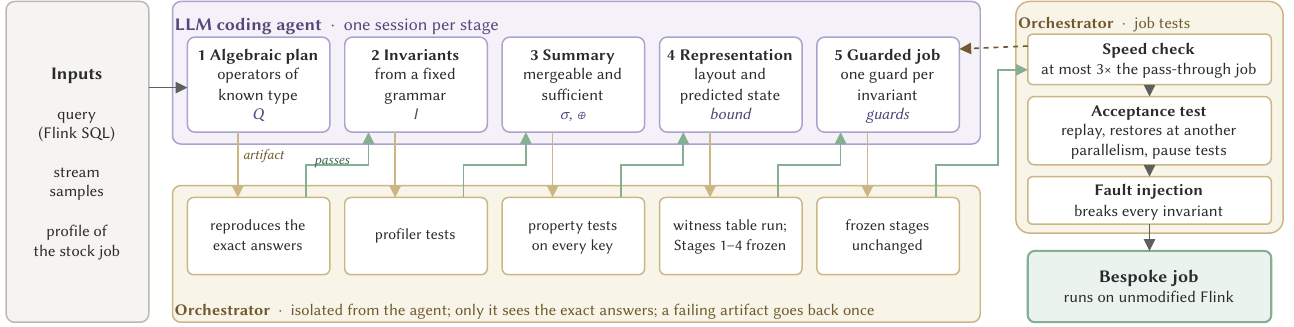}
\caption{SLIM synthesizes one Flink job per continuous query: an LLM agent works through five stages, each computing one object of Section~\ref{sec:foundations} (italic); an orchestrator the agent does not control checks each stage's artifact before the next starts and then tests the job, which runs on unmodified Flink (Section~\ref{sec:pipeline}).}
\label{fig:overview}
\end{figure*}

\paragraph{Our Approach: SLIM\@.}
This paper presents SLIM (for synthesized, lean, invariant-guarded, minimal-state jobs), a synthesis pipeline that addresses this problem by structuring the agent around an analysis of what a query must keep. The analysis (Section~\ref{sec:foundations}) defines a query's output under Flink's watermark semantics, bounds the state any exact job must keep given invariants of the data, and determines which invariants are cheap to guard. In each of the pipeline's five stages (Section~\ref{sec:pipeline}), the agent computes one object of the analysis: an algebraic plan, tested invariants, a mergeable summary, a state representation with its predicted size, and a guarded job. An orchestrator that the agent does not control checks every artifact, tests the job, and injects faults that break every invariant it relies on. We implement SLIM on Apache Flink: the resulting job is an ordinary program on the unmodified engine and keeps its exactly-once checkpointing and rescaling. Only the plumbing is Flink's: the analysis needs what any stream processor with watermarks, keyed state and consistent checkpoints provides, and porting SLIM to another such engine would mean rewriting its fixed source, sink and checkpoint helper.

\paragraph{Bespoke Jobs Are an Order of Magnitude Cheaper.}
On all 15 stateful queries of the Nexmark benchmark~\cite{tucker2002nexmark}, run under its own procedure and reference configuration, two independent attempts of SLIM are exact on the admitted input on all 118 fault-injected streams and use \textbf{25$\times$} less CPU than stock Flink in geometric mean (Figure~\ref{fig:aggregate}); we call this ratio of stock Flink's CPU to the job's the \emph{gain}. On the seven stateless queries, where there is no state to remove, the gain is 7.8$\times$. Even against stock Flink's fastest correct tuning, SLIM's slower attempt uses 2.4--79$\times$ less CPU.
The gain needs both what the job keeps, \emph{SLIM state}, and the code that runs, \emph{SLIM operators} (Section~\ref{sec:overview}). A plain DataStream translation of the stock plan gains only 1.6$\times$, and the gain grows with the state a job eliminates. On a perturbed generator and a real trace, SLIM's correctness invariants still hold and its jobs keep large gains. The invariants it exploits are the common ones, the watermark delay a query already declares and unique identifiers, not artifacts of Nexmark's generator. Without the structure, the same agent's jobs rely on assumptions nothing checks, and three give wrong answers on our fault-injected streams where stock Flink is exact, and a job that is not shown exact does not count. With a smaller, cheaper model in its place, the pipeline's jobs on one query per class are as fast and pass the same checks: the checks, not the model, make them safe.

In this paper, we make the following specific contributions:
\begin{enumerate}
\item A semantics of continuous queries on parallel streams under Flink's watermarks, and per-query bounds on the state an exact job must keep under guarded invariants, including the price of keeping less (Section~\ref{sec:foundations}).
\item SLIM, a five-stage pipeline in which an LLM agent computes these objects and an orchestrator checks each one, producing jobs that run inside unmodified Flink (Sections~\ref{sec:overview} and~\ref{sec:pipeline}).
\item An evaluation on Nexmark, a perturbed generator, a real trace and the Yahoo Streaming Benchmark (YSB) that measures each job against stock and tuned Flink and breaks every invariant it relies on (Section~\ref{sec:eval}).
\end{enumerate}

\section{Overview of SLIM}
\label{sec:overview}

\paragraph{A Bespoke Job Is Defined by a Query and Its Data.}
The input of SLIM is a continuous query in Flink SQL, samples of its stream, and a profile of the running stock job. Its output is a Flink DataStream job, a program written against Flink's lower-level API rather than SQL, that computes the same result. The job runs on an unmodified Flink cluster behind a fixed source and sink. The source carries Flink's watermark exactly as the stock SQL job declares it, so the job inherits the query's event-time semantics (Section~\ref{sec:semantics}). The job keeps all of its state in Flink's checkpoints, either as Flink-managed state or as heap state the operator writes into the checkpoint itself (\emph{operator-owned state}), so it keeps Flink's exactly-once delivery, recovery and rescaling.

\paragraph{Two Levers: SLIM State and SLIM Operators.}
Everything between source and sink may change, and the changes fall into two groups. The first is SLIM state: what the job keeps, how it represents it, and when it evicts it, decided from the query and the invariants of its data. The second is SLIM operators: the job replaces the planner's generic operators with code written for this query, with fused stages, typed records instead of generic rows, and object reuse. Both levers are available only because the query and its data are known when the job is written; Section~\ref{sec:eval-state} estimates how much each contributes.

\paragraph{A Rule Base Cannot Enumerate the Jobs.}
The analysis fixes \emph{what} a job must keep, not \emph{how}. Table~\ref{tab:classes} gives one summary per class of operator, but a query combines classes with selections, projections and a downstream consumer, and the summary that meets its bound depends on all of them and on the data. Under a uniqueness invariant, a join whose other side is filtered keeps only a small mark per identifier (Example~\ref{ex:join}). Even the operator class, the invariants relied on, the selection and the consumer together do not fix the summary. In SLIM's jobs, a session window and a window count share all four, yet one keeps a list of sessions and the other a count per window. A compiler could compose summaries from rules per class, but each combination still needs its own physical operator, with a layout, a guard and their checkpointing. Across the 15 stateful queries, SLIM's jobs combine operator class, invariants, selection and consumer in almost as many ways as there are queries, so writing these operators is most of the work, and SLIM has an agent write each one.

\paragraph{Structure Makes the Agent Reliable.}
A single prompt leaves the agent to decide alone which properties to trust and how to check them. SLIM instead splits synthesis into five stages, each producing one object of the analysis and checked by an orchestrator the agent does not control (Figure~\ref{fig:overview}, Section~\ref{sec:pipeline}). The structure does not make the agent smarter; it turns every decision the agent takes into an artifact that can be inspected and checked.

\paragraph{Scope.}
A bespoke job relies only on invariants the user has accepted and the job guards, of kinds users already declare: the delay $\delta$ of bounded disorder is the query's watermark delay, and uniqueness is a primary key, which Flink SQL accepts without checking. Stage~2 proposes them, and the user may also declare them. A bespoke job starts from retained input or from the present; taking over the state of a running stock job is future work.

\section{What a Query Must Keep}
\label{sec:foundations}

An exact job must remember only what about the past can still change its output, and an invariant of the data shrinks what can. In this section, we make this precise: what a continuous query computes on a parallel stream (Section~\ref{sec:semantics}), the minimal state an exact job must keep under given invariants (Section~\ref{sec:bound}), and how that state is represented and guarded (Sections~\ref{sec:summaries}--\ref{sec:guards}). The tools are established (indistinguishable prefixes, entropy and Little's law), but we compute them per query, from parameters of its data, so that each result becomes an object one stage of the pipeline must produce (Figure~\ref{fig:overview}). We start from the running example.

\begin{example}[A join with at most one partner]
\label{ex:join}
Let the query join each bid with its auction and keep the auctions of category~$c$ (Figure~\ref{fig:idea}). Without invariants, every retained bid may still meet a future auction with its identifier, and the state is linear in the number of bids. Under guarded uniqueness, the job must tell apart three statuses per identifier: not seen, seen in another category, and seen in category~$c$ (Section~\ref{sec:bound} makes this precise). The first two differ only on a continuation that brings a second auction with the identifier, valid after \emph{not seen} and a violation after \emph{seen in another category}, so the guard's signal is what tells them apart. Over dense identifiers that arrive in order, the seen ones form an interval and only the category bit remains, at the entropy of the category. The rows of category-$c$ auctions are payload.
\end{example}

\subsection{Streams, watermarks and the output}
\label{sec:semantics}

Records $a \in \Sigma$ carry a key $k(a)$ and an event time $\tau(a)$; $\Sigma^*$ is the set of finite streams. The input is append-only: each record is an event, never updated or deleted, as in Nexmark, the taxi trace and YSB; inputs that update or delete earlier records (changelogs, such as change-data capture) are outside our scope. The input consists of $P$ \emph{splits} $x_1, \dots, x_P$, sequences such as Kafka partitions. An execution delivers a \emph{merge} $\mu$ of them: an interleaving that keeps each split's order. Split $j$'s watermark $W_j$ is the largest event time seen so far in $x_j$ minus a delay $\delta$. An operator's watermark is $W = \min_j W_j$, as Flink computes it, and a record is \emph{on time} if it is not behind its operator's watermark. Under these \emph{watermark semantics} $Q_W(\mu)$, operators other than windows apply their batch semantics to the records they receive and never drop one. A window operator adds a record to a window only if the window has not yet fired, and a window fires when $W$ passes its end. The output is a multiset of rows with signed multiplicities, so that retractions are negative~\cite{budiu2023dbsp}, and it is compared as the sink observes it.\footnote{For an upsert sink, the last row per key; for ties in a top-$k$, any of the tied rows.} The \emph{admissible outputs} of an input are $\{Q_W(\mu)\}$ over all its merges, the outputs stock Flink can produce. In Example~\ref{ex:join}, a bid that arrives before its auction waits in the join's state whatever the merge, so every merge gives the same output. Only window operators make the output depend on the merge, through late records.

The invariant $D_\delta$ is the set of streams in which every record arrives at or ahead of its split's watermark, $\tau(a) \ge W_j$, that is, the streams whose disorder within every split is at most $\delta$. On them, every merge gives the same output.

\begin{theorem}[Exact on the admitted input]
\label{thm:stop}
Let a job's window operators follow Flink's watermark rule and its other operators evict a key only once the operator's watermark $W$ passes the key's \emph{closing time} $e_k$, the earliest event time after which nothing the job kept for the key is needed for the key's later output (Section~\ref{sec:bound}). Let the job rely on an invariant $I$ and set aside every record outside $I$ before the record changes any state, where for bounded disorder a record counts as outside $I$ when it is behind the watermark $W$ of the operator that would evict its key. Call the input without the records set aside the \emph{admitted input}. Then:
(a)~at every committed checkpoint, the job's committed output equals $Q_W(\mu)$, for some merge $\mu$, of the admitted input up to that checkpoint, under the input's watermarks, on every key whose output the job has emitted (every key, unless the job emits a key's output only when the key closes, and then every key closed by then), and on all keys at the end of the input, whatever the scheduling, failures, restores or parallelism;
(b)~if the job has no window operators, or the admitted input lies in $D_\delta$ under the input's watermarks, that output is unique and equals the batch answer on the admitted input;
(c)~a job that instead stops at the first record outside $I$ admits a prefix of each split: it stops or is exact.
\end{theorem}

\noindent Which of two repeated records is admitted can depend on the merge, so the admitted input is fixed by the run, not by the input alone. The theorem assumes the job implements its plan and guards correctly, which the pipeline tests rather than proves. It is the correctness target of every job: the acceptance test and the fault-injected streams check that the output is exact on the admitted input and that every record set aside lies outside the invariant (Section~\ref{sec:pipeline}). A finer statement, proof sketches and notes on the theorem are in \apx{app:theory}.

\subsection{Minimal state}
\label{sec:bound}

Two prefixes $u, v$ are \emph{distinguishable} if some continuation $w$ with $uw, vw \in I$ makes them emit different outputs while reading $w$, or makes exactly one of $uw, vw$ leave the invariant~$I$. Without invariants ($I = \Sigma^*$), indistinguishability is the classical Myhill--Nerode congruence of the query generalized from acceptance to output~\cite{hopcroft2006automata}, which forces worst-case state because no future input can be ruled out. A guarded invariant $I \subset \Sigma^*$, the set of streams the data can produce, changes which prefixes are distinguishable: continuations outside $I$ no longer count, although the guard's signal can add a distinction (Example~\ref{ex:join}). This can drop the information-theoretic state bound from linear in the stream to constant, or to linear in the number of keys. Let a \emph{residual} $\kappa$ map prefixes to values such that $\kappa(u) \neq \kappa(v)$ implies that $u$ and $v$ are distinguishable; the finest such $\kappa$ gives the strongest bound.

\begin{theorem}[Entropy bound]
\label{thm:entropy}
For data drawn from any distribution over $I$, every deterministic implementation that is exact on $I$ and signals the first record outside $I$ has expected state, measured as a self-delimiting checkpoint (one whose encoding marks its own end), of at least $H(\kappa)$ bits after $n$ records. For a key-partitioned query and invariant with independent keys, so that the residual is the tuple of per-key residuals $\kappa_k$ and, given which keys are live, these are mutually independent, $H(\kappa) = H(K_n) + \sum_k \Pr[k \in K_n]\, H(\kappa_k \mid k \in K_n)$, where $K_n$ is the set of keys whose residual $\kappa_k$ is not the initial one.
\end{theorem}

\begin{proof}
Equal states give equal outputs and signals on every continuation, so $\kappa$ is a function of the state; hence $H(\kappa) \le H(\text{state}) \le$ its expected length, by Kraft's inequality.
\end{proof}

\noindent In plain terms, a checkpoint needs at least as many bits as it takes to tell apart every past that can still change the output or make a guard fire; Example~\ref{ex:join} is an instance. For bounded disorder, the job signals a record behind the evicting operator's watermark, which is weaker than leaving $D_\delta$; the bound then holds with $I$ the set of streams the guard accepts.

To make the bound computable from data, we charge each attribute the query decides on (keys, filtered attributes, compared timestamps, aggregates) its entropy under a model with the measured key structure and marginals. Each attribute the query only copies to the output is charged its raw size, each distinct value once. The estimate is thus about the state of a job that encodes each attribute separately: correlations between attributes, which it ignores, only lower the bound, so a job can sit below the estimate but not below the bound. The pipeline uses this estimate twice: Stage~4 predicts each job's state from it before any code exists, and Section~\ref{sec:eval-predict} compares the jobs against it.

\begin{corollary}[The price of less state]
\label{cor:price}
If a job exact on $I$ that signals the first record outside $I$ is in the same state after two prefixes $u, v \in I$ that are distinguishable without invariants, then some continuation $w$ takes both $uw$ and $vw$ outside $I$, and the job's output is wrong on at least one of them unless it stops, drops a record or recomputes from retained input.
\end{corollary}

\begin{proof}
Some $w$ gives $uw$ and $vw$ different outputs. If both lay in $I$, the job, exact on $I$, would give them different outputs; if only one did, it would signal on one but not the other; either way it could not be in the same state after $u$ and $v$. So both leave $I$, and since equal states give equal outputs on $w$, the job is wrong on at least one of them.
\end{proof}

\noindent A job below the bound without invariants merges such prefixes, so no state reduction comes for free: past a violation, the job has lost what the exact answer needs. Stock Flink's windows pay the same price, which is why they drop late records. The corollary is why SLIM guards every invariant a job's correctness depends on (Section~\ref{sec:guards}).

The bound depends on whether keys stop mattering. A query is \emph{time-closable} if its windows, a range predicate on time attributes, a grouping by a unit of time such as the day, or a keep-last-by-event-time rule fix $e_k$. Once the watermark passes $e_k$, the key is \emph{dead}, and under $D_\delta$ a dead key and an unseen key are indistinguishable.

\begin{proposition}[Expected live state, an upper bound]
\label{prop:live}
For a time-closable query under guarded $D_\delta$ and stationary arrivals, the bound of Theorem~\ref{thm:entropy} is, in steady state, at most $\sum_i \lambda_i (\ell_i + h)(H_i + b_i) + P \log_2 T$, independent of the length of the stream up to the term $P \log_2 T$, which grows only logarithmically. Here, for each type $i$ of retained item, $\lambda_i$ is its arrival rate per second of event time, $\ell_i$ its expected closing delay after its first record, $h$ the watermark lag ($\delta$ plus the skew between splits), $H_i$ the entropy of its residual, its identifier included, $b_i$ its payload, and $T$ the number of distinct timestamps. For the other classes of Table~\ref{tab:classes}, the bound grows with the number of keys ever seen.
\end{proposition}

\noindent This is Little's law~\cite{little1961proof} in event time. It separates classes of queries (Table~\ref{tab:classes}): stateless queries can gain only from specialized operators; time-closable ones need only live state, whatever their plan keeps; the others need state per key ever seen, but often far less of it than the plan keeps. The pipeline uses it to decide what a job may evict: Stage~4's check rejects a finite lifetime that no confirmed correctness invariant justifies.

\begin{table}[t]
\caption{The state each class of stateful operator must keep (Theorem~\ref{thm:entropy}, summed over keys by its decomposition; summaries: Section~\ref{sec:summaries}; time-closable: an upper bound, Proposition~\ref{prop:live}), and the summary that meets it, up to an indexing term or 2 bits per distinct member. $m$: keys seen; $R$: key range; $\phi$: share of keys in the category; $H_2$: binary entropy; $b$: row payload; pending: bids waiting for their auction; $\mathit{agg}_x$, $n_x$: key $x$'s aggregate and rows; $H_{\mathrm{ord}}$: entropy of the ranking attribute.}
\label{tab:classes}
\footnotesize
\setlength{\tabcolsep}{2.5pt}
\begin{tabular}{>{\raggedright\arraybackslash}p{2.2cm}>{\raggedright\arraybackslash}p{2.8cm}>{\raggedright\arraybackslash}p{2.8cm}}
\toprule
\textbf{Class} & \textbf{Bound (bits)} & \textbf{Summary} \\
\midrule
equi-join, one side unique & $H(K_n) + m H_2(\phi) + \phi\,m\,b + $ pending & key interval, category bits, rows verbatim \\ \addlinespace[2pt]
time-closable & at most $\sum_i \lambda_i(\ell_i{+}h)(H_i{+}b_i) + P \log_2 T$ & ring buffer of live keys \\ \addlinespace[2pt]
per-key aggregate or top-$k$ & $H(K_n) + \sum_x H(\mathit{agg}_x)$; top-$k$: $\sum_x \min(k, n_x)(H_{\mathrm{ord}} + b)$ & fixed-width fields; $k$ rows per key \\ \addlinespace[2pt]
distinct members per group & $\sum \log_2 \binom{R}{m}$ & Elias--Fano, within 2 bits per member \\ \addlinespace[2pt]
many-to-many join & payload of both sides & rows, each distinct value once \\
\bottomrule
\end{tabular}
\end{table}

\subsection{Mergeable summaries}
\label{sec:summaries}

A job represents its state by a summary of the prefix. A \emph{summary} is an exact mergeable summary~\cite{agarwal2012mergeable}, unlike a sketch: a monoid homomorphism $\sigma: \Sigma^* \to (S, \oplus, \iota)$. It is \emph{sufficient} if equal summaries imply indistinguishable prefixes. A homomorphism gives a parallel job what a fold does not. Since $\sigma(ua) = \sigma(u) \oplus \sigma(a)$, the summary can be computed on batches before the network shuffle and merged downstream; aggregation before the shuffle~\cite{larson2002preagg,li2005nopane} is thus a property of the summary. Because partials of a key arrive from several upstream tasks in any order, the merge must also be commutative. Each summary we use (Table~\ref{tab:classes}) has these properties, and the table's caption states its overhead over the bound.

\subsection{Guards}
\label{sec:guards}

A guard turns an invariant into a contract. Every invariant on which correctness depends must be \emph{guarded}: the job checks it on every record, before the record changes any state, so the guard must see each record before any summary absorbs it, including a pre-aggregation before the shuffle. The guard \emph{fires} on a record that violates it, and the job's \emph{violation policy} decides what follows. By default, the job \emph{sets the record aside}: it sends the record to a side output and raises an alert. Flink's \texttt{DROP} mode of constraint enforcement and its windows' handling of late records drop such records the same way, but silently. The job then continues as it would have without that record, except that the record may have advanced the watermark, and Theorem~\ref{thm:stop} holds for the admitted input, under the input's watermarks; every record set aside is reported. A record with a far-future event time advances the watermark, so later valid records fall behind it and are set aside. Inside windows this is exactly Flink's behavior; outside them, it is the price of keeping less state. This is not vacuous: a job that set every record aside would be exact on an empty admitted input, but a guard fires only on a record that violates its invariant, and on valid input none fires (Section~\ref{sec:eval-reliable}). The policy is configurable per invariant, and a strict mode, as Flink's constraint enforcement offers in its default mode, stops at the first violation; the committed output is then exact up to the stop (Theorem~\ref{thm:stop}), and the query resumes from retained input, on the stock job or on a bespoke job resynthesized without the violated invariant.

A guard has state of its own, and its cost depends on the invariant. Bounded disorder needs only a comparison with the operator's watermark. Uniqueness needs the set of keys seen, which is free in a join on that key while the join holds it; once the job evicts a key, the guard keeps its identifier (one bit per identifier when identifiers are dense), so a repeat after eviction is still caught. A closing-time guard remembers which keys it has retired, an exact set of identifiers, since any later record of such a key is a violation; it costs one identifier per closed key, unless the query itself ignores those records, so it saves a key's payload, not the key. A job can also keep state for an \emph{allowed lateness} $L$ past the watermark, as Flink's windows can, accepting records up to $L$ late at live state linear in $L$ and still constant in the length of the stream; on Nexmark we use $L = 0$, the query's own watermark delay, and Section~\ref{sec:eval-beyond} varies it on a taxi query.

\section{The Synthesis Pipeline}
\label{sec:pipeline}

In this section, we describe the five stages of the pipeline and the checks that follow them (Figure~\ref{fig:overview}). The pipeline separates design from implementation and correctness from optimization. The stages follow stepwise refinement~\cite{wirth1971stepwise}: each fixes one object of Section~\ref{sec:foundations} in the order in which each needs the last (invariants are stated over the plan's relations and keys, the summary needs both, the layout the summary, and the job all four), and, as in translation validation~\cite{pnueli1998translation}, the orchestrator checks each run's artifact instead of trusting the agent that produced it. A stage ends where its object can be checked before anything is built on it, so merging two stages would lose a check, and splitting one would give no new object to check. Each stage is a separate session of the coding agent, with its own brief and the artifacts of the earlier stages. After each, an orchestrator running as a different operating-system user checks the artifact mechanically, and a failing artifact is returned once with the checker's errors; the speed check below has its own rounds. Stage~4's check also rejects any lifetime of a kept item, the time after which the job would evict it, that no confirmed correctness invariant justifies. Once Stage~4 passes, Stages~1--4 are frozen, so the job must work with the invariants the profiler confirmed; a run that ends without a job leaves the query on stock Flink. Only the orchestrator sees the exact answers, so the agent cannot fit its job to them.

\paragraph{The Job's Contract.}
With the job, SLIM returns its contract: the correctness invariants it relies on, stated as declarations on its input (a key, a watermark delay, a closing-time field), each with the guard that enforces it. The user accepts the contract before the job is deployed; for an invariant the user rejects, the pipeline reruns without it, which costs gain.

\paragraph{The Invariant Grammar.}
Stage~2's invariant grammar (Table~\ref{tab:grammar}) is a parameter of the pipeline. Its correctness templates are the kinds of constraint known to let a continuous query keep less state: following Babu et al.~\cite{babu2004kconstraints}, bounded disorder and uniqueness (their ordered-arrival and many-one-join k-constraints), referential integrity and clustered arrival, which bound when a key can still receive records, and punctuations~\cite{tucker2003punctuation}, which close a key. A bound is never a constant the profiler observes: it is the query's watermark delay, a field the records carry (such as an auction's closing time), or a value the user declares, so an observed lifetime cannot become an eviction bound. Together the templates bound when a key's records stop (its lifetime) and how many it has (its multiplicity), the two ways a key's state stops mattering; a query whose savings need another kind of invariant loses that gain. Other kinds of invariant shrink each kept item rather than the set kept, such as a value range, a functional dependency or NOT NULL, which saves at most a bit. Others cost more to guard than they save, such as per-key order or a correlation across keys, whose guard must track many keys at once. A new template needs only a profiler check, a guard, a fault injection and a probe, as the five correctness templates of Table~\ref{tab:grammar} have. Every template must be checkable, and the agent's freedom lies in the summaries and operators the invariants enable, which no grammar enumerates (Section~\ref{sec:overview}).

\paragraph{The Running Example through the Stages.}
For the join of Example~\ref{ex:join}, Stage~1 writes the plan as an equi-join of bids with the category-$c$ auctions on the auction identifier and checks that it reproduces the exact answers on a recorded stream. Stage~2 proposes that auction identifiers are unique, as a correctness invariant, and the profiler confirms it on the samples. Stage~3 defines the summary of Figure~\ref{fig:idea}: per identifier one of three statuses, the rows of category-$c$ auctions, and the bids still waiting for their auction, with a merge that the property tests check. Stage~4 lays the statuses out as a small mark per identifier seen, predicts the state, and gives a witness table that the orchestrator runs on the plan. A witness table lists, for each pair of statuses the layout keeps apart, a prefix of each and a continuation on which the plan's outputs differ. A later bid on the identifier waits after \emph{not seen}, is dropped after \emph{other category} and is joined after \emph{category~$c$}, and a second auction with it is a violation in the last two. That the three statuses react differently shows that they are distinguishable, not that the layout is minimal. Stage~5 writes the Flink job with a guard that fires when an identifier arrives a second time, and the fault-injected streams repeat identifiers near and far to check that it does.

\paragraph{Checkpointing Operator-Owned State.}
Stage~5 operators may keep \emph{operator-owned state}: compact heap structures partitioned by key group (the unit in which Flink assigns keys to subtasks), such as bitsets, ring buffers or open-addressing maps, with one watermark timer per subtask instead of one per key, which takes the LSM state backend off the per-record path. A fixed helper, part of the pipeline's plumbing like the source and the sink, checkpoints these structures incrementally and restores them at any parallelism, so Flink rescales the state as its own. The code scan rejects any other way of checkpointing operator state. Jobs whose answers need large payloads keep them in Flink-managed ForSt state instead (Flink~2's LSM state backend), which Flink checkpoints incrementally.

\begin{table*}[t]
\caption{Stage~2's invariant grammar: the job guards the correctness invariants and not the performance invariant. A key's closing time $e_k$ is a field its records carry or a bound the user declares, never a constant read off the samples \apxp{app:closing}.}
\label{tab:grammar}
\footnotesize
\setlength{\tabcolsep}{4pt}
\begin{tabularx}{\textwidth}{@{}ll*{4}{>{\raggedright\arraybackslash}X}@{}}
\toprule
\textbf{Template} & \textbf{Kind} & \textbf{Predicate} & \textbf{Profiler check} & \textbf{Guard state} & \textbf{Fault injection} \\
\midrule
\texttt{unique(R.k)} & correctness & $\forall i \neq j:\ r_i.k \neq r_j.k$ & key multiplicity & seen-key set (free in a join on $k$) & repeat a key, near and far \\
\texttt{bounded\_disorder($\delta$)} & correctness & $\tau(a) \ge \max_{\text{prior}} \tau - \delta$ per split & max lag per split & none: a watermark comparison & late by $\delta+1$\,s and $\delta+20$\,s \\
\texttt{referential\_bound(C, P, $B$)} & correctness & a child of $P$ arrives before its parent's $e_k$ & children past their bound & the parents retired & a child 1\,s and 20\,s past its bound \\
\texttt{clustered\_arrival(R.k, $B$)} & correctness & every record of $k$ arrives before $e_k$ & records past their key's span & the keys retired & a record past its key's span \\
\texttt{punctuation(R.k, closer)} & correctness & no record of $k$ follows its closer & records after the closer & the keys retired & a record after the closer \\
\texttt{dense\_increasing(R.k)} & performance & $r_i.k$ dense and increasing & gaps and order & none: fast path, map fallback & sparse, out-of-order keys \\
\bottomrule
\end{tabularx}
\end{table*}

\paragraph{Speed Check.}
The speed check gives the agent the feedback a performance engineer tuning the job would have. The orchestrator measures the Stage-5 job on the agent's machine, with the benchmark's metric from an empty start (Section~\ref{sec:eval-setup}), against the \emph{pass-through job}, which reads the stream and passes every bid through to the sink. If the job costs more than three times the pass-through job, the measurement and a CPU profile return to Stage~5 for up to two more sessions, and a job still above the target gets up to two more on the reference cluster, where the measurement includes the restore; a new version is kept only if it passes the acceptance test. A job still above the target after its last session keeps its fastest version that passed the acceptance test.

\paragraph{Acceptance Test.}
The job must pass the \emph{acceptance test} \apxp{app:gate}: replay, and restores from a savepoint (a snapshot of the job's state taken on demand) at a lower, a higher and a non-dividing parallelism, on the recorded stream and on a copy of it that crosses a midnight. Every savepoint is inspected for state outside Flink's keyed state, which the code scan already forbids beyond the fixed source and sink. Restores at another parallelism are then safe, because every entry of the keyed state belongs to one key group \apxp[Proposition]{prop:rescale}. The acceptance test also includes a code check that rejects processing time in event-time jobs and, for stateful queries, two pause tests that write the recorded stream in two halves, 60 seconds apart, while the job runs, once from the start and once after a restore; the job must stay exact, so it closes windows and evicts state only on the watermark.

\paragraph{Fault Injection.}
Before injecting faults, the orchestrator runs the job with the default violation policy on \emph{set-aside probes}: copies of the recorded stream that each break one correctness invariant, which test that every guard runs before the record changes any state. A failing probe returns to Stage~5, and a new version replaces the job only if it is exact on the admitted input on every probe in three runs. Then it injects faults. For every correctness invariant, it breaks the invariant in two copies of the recorded stream, once slightly and once grossly, on records that reach the query's answer or its state. Every declared performance invariant (\texttt{dense\_increasing}) gets one stream that breaks it. Every event-time-windowed query gets two streams with late records, which its windows may count or drop as Flink's do. On each \emph{fault-injected stream}, the job's output must equal the exact answer on the admitted input, and every record it sets aside must be an injected one. The checks need no knowledge of the workload beyond the stream's schema, which is how the pipeline ran unchanged on two further workloads (Section~\ref{sec:eval-beyond}). Table~\ref{tab:rests} separates what is proven from what the pipeline checks and what is trusted.

\begin{table}[t]
\caption{What SLIM's guarantees rest on. Proven: \apx{app:theory}, for a job that implements its plan and guards. Checked: by the pipeline, on test streams, not proven. Trusted: taken as correct.}
\label{tab:rests}
\footnotesize
\setlength{\tabcolsep}{2pt}
\begin{tabular}{>{\raggedright\arraybackslash}p{1.55cm}>{\raggedright\arraybackslash}p{1.45cm}>{\raggedright\arraybackslash}p{2.6cm}>{\raggedright\arraybackslash}p{2.2cm}}
\toprule
\textbf{Guarantee} & \textbf{Proven} & \textbf{Checked} & \textbf{Trusted} \\
\midrule
Exact on the admitted input, or stop & Theorem~\ref{thm:stop} (sketch) & Stage~1 replay; acceptance test; fault-injected streams & Flink's runtime; batch oracle; fixed source and sink \\ \addlinespace[2pt]
Guards fire only on violations & --- & fault-injected streams; no firing on valid runs & --- \\ \addlinespace[2pt]
State bound & Theorem~\ref{thm:entropy}, Corollary~\ref{cor:price}, Proposition~\ref{prop:live} (sketch) & Stage~3 property tests; Stage~4 witness table & the fitted model behind the estimated bound \\ \addlinespace[2pt]
Rescaling & \apx[Proposition]{prop:rescale} & savepoint inspection; restores at another parallelism & Flink's key-group redistribution \\
\bottomrule
\end{tabular}
\end{table}

\section{Evaluation}
\label{sec:eval}

We evaluate SLIM on the Nexmark benchmark, on a real trace and on the Yahoo Streaming Benchmark~\cite{chintapalli2016ysb}. The evaluation answers five questions:
(1)~How much CPU do SLIM's jobs save against stock and tuned Flink (Section~\ref{sec:eval-main})?
(2)~Where does the gain come from: from leaving SQL, from a faster state backend, or from the state the analysis removes (Section~\ref{sec:eval-state})?
(3)~Are the jobs exact on the benchmark, and exact on the admitted input when an invariant they rely on breaks, and is the pipeline's structure needed for that (Section~\ref{sec:eval-reliable})?
(4)~Does the gain depend on regularities of Nexmark's generator (Section~\ref{sec:eval-beyond})?
(5)~What does a job cost to synthesize (Section~\ref{sec:eval-cost})? \ifextended Per-query results and further experiments are in the appendix.\else Per-query results and further experiments are in the extended version~\cite{perlitz2026slim}.\fi

\subsection{Setup}
\label{sec:eval-setup}

\paragraph{Workload.}
We use the Nexmark benchmark~\cite{tucker2002nexmark} as maintained for Flink~\cite{nexmark2025flink}, the benchmark that work on stream-processor state reports on~\cite{mei2025flink2,zapridou2026prefetch,delmonte2020rhino,hoffmann2019megaphone,lee2023flowkv}: all 22 of its queries that run on Flink~2.3. Fifteen of them keep state across events (joins, aggregates, top-$k$, windows); seven are stateless filters and projections. Nexmark's queries and their Flink implementations are public, so the model may have seen them; the taxi queries of Section~\ref{sec:eval-beyond} were written for this paper.

\paragraph{Hardware and Configuration.}
Every Nexmark measurement runs on four AWS m7i.4xlarge machines under Nexmark's reference configuration: eight 8\,GB TaskManagers with one slot each, the ForSt state backend, which this configuration uses for Flink~2 in place of RocksDB, and incremental exactly-once checkpoints every 30 seconds. The configuration and procedure are Nexmark's own, not ours, and on our machines stock Flink costs about 0.7 of the CPU Nexmark publishes for it \apxp{app:setup}, so the baseline is no weaker than the reference.

\paragraph{Procedure and Metric.}
We run Nexmark's own procedure: 150 million events of warm-up, a checkpoint, a restore from that checkpoint, and 50 million measured events; the restore counts toward the measured cost. We report its metric, Cores$\times$Time, the CPU seconds the TaskManagers spend on the measured events. The generator runs unthrottled inside the job and is charged to it, so Cores$\times$Time is the reciprocal of per-core throughput, and the generator's own cost bounds the gain on inexpensive queries. We call the ratio of stock Flink's Cores$\times$Time to a job's its \emph{gain}.

\paragraph{Baselines.}
We compare against Flink itself, so that the same query on the same engine under the same procedure isolates what SLIM state and SLIM operators contribute; a faster engine would speed up the stock plan's operators but not change the state the plan keeps (Section~\ref{sec:related}). \emph{Stock} Flink runs each query exactly as Nexmark distributes it, under Nexmark's reference configuration with its state-backend settings unchanged. \emph{Tuned} Flink, the \emph{best tuning}, is the fastest of several tunings that need no new code and pass the acceptance test \apxp{app:tuned}. \emph{Plain} is a direct DataStream translation of the stock plan. \emph{StreamFusion}~\cite{streamfusion2026}, a native accelerator for Flink SQL, runs each query under the same setup on the Flink version it supports \apxp{app:tuned}. The \emph{one-prompt agent} is an ablation of SLIM's structure and its simplest alternative: the same coding agent, told the same techniques in a single prompt that states the analysis's opportunities informally, without stages, checks, or the fixed source and sink, once per query (Section~\ref{sec:eval-vs}).

\paragraph{SLIM's Runs.}
SLIM's agent is Claude Code with Claude Opus~5.5. The pipeline, frozen before any run reported here, ran twice on each of the 22 queries; we report both attempts, so that no attempt is chosen after its result. The setup follows a real deployment: the pipeline's data come only from the start of the stream, as a deployment observes its history. Stage~2's samples and every test stream precede the measured events, and no record or exact answer from those events reaches the agent. The agent's one view of the measured run is the speed check's CPU time and profile (Section~\ref{sec:pipeline}), the view a performance engineer tuning the job on its own workload would have; the fastest tuning is chosen on the same measurement.

\paragraph{Measurement.}
We report medians of interleaved runs. The baselines and SLIM's jobs ran on separate clusters of the same configuration, which cost the same for stock Flink to within 2\% \apxp{app:setup}.

\subsection{Main results: SLIM's jobs use \texorpdfstring{25$\times$}{25x} less CPU than stock Flink}
\label{sec:eval-main}
\begin{figure*}[t]
\centering
\includegraphics[width=\textwidth]{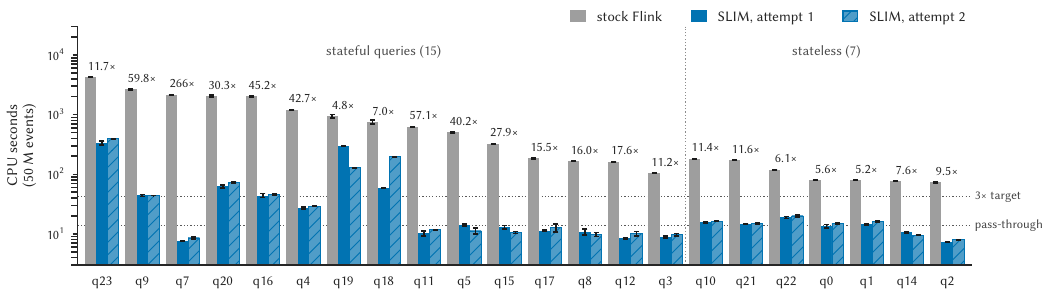}
\caption{SLIM's jobs use 3.2--282$\times$ less CPU than stock Flink, attempt by attempt, on all 22 Nexmark queries. CPU seconds over Nexmark's 50 million measured events (log scale) for stock Flink SQL and SLIM's two independent attempts per query (medians of each arm's interleaved runs; whiskers: range of the runs); above each query, the geometric mean of the two attempts' gains. Dotted: the pass-through job, which passes every bid through to the sink, and the speed check's target, three times it; a job can cost less than the pass-through job because it filters early and sends fewer records to the sink. Geometric-mean gain: 25$\times$ on the stateful queries and 7.8$\times$ on the stateless ones, which have no state to remove, so all of their gain comes from SLIM operators. Per-query numbers: \apx[Table]{tab:main} (stateful) and \apx[Figure]{fig:gainmap}.}
\label{fig:teaser}
\end{figure*}

On the 15 stateful queries, SLIM's jobs use \textbf{25$\times$} less CPU than stock Flink in geometric mean over both attempts (per query in Figure~\ref{fig:teaser}), and every attempt gains at least 3.2$\times$. Figure~\ref{fig:aggregate} sets this against the other ways of speeding up stock Flink that we measured. On these queries, the plain translation, the best tuning and StreamFusion gain at most 1.9$\times$ in geometric mean (StreamFusion 1.2$\times$); the one-prompt agent, an ablation of SLIM whose jobs are not all exact, gains 25$\times$ (Section~\ref{sec:eval-vs}). Declaring a primary key does not close the gap: it lets Flink's join store one row per key instead of a list, but every row stays, because a later record may still match it. On the stateless queries, where there is no state to remove, SLIM's jobs gain 7.8$\times$, and object reuse, the one tuning that applies to them, 1.9$\times$, so SLIM's jobs are 4.1$\times$ faster than the best tuning there. The smallest stateful gains are on the top-$k$, the keep-last query and the smaller join with a unique side, whose answers need much of the state stock Flink keeps.

\paragraph{Tuning Does Not Close the Gap.}
The fastest tuning that passes the acceptance test makes stock Flink 1.02--6.2$\times$ faster; SLIM's slower attempt still uses 2.4--79$\times$ less CPU than that tuning \apxp[Table]{tab:tuned}. Tunings that change the answer do not count. The interval-join rewrites of the two time-closable joins fail the acceptance test, and so do three of the ten state time-to-live variants; the other time-to-live variants cannot be shown exact.

\paragraph{Every Run Yields a Job.}
All 44 runs produced a job, and the two independent attempts are within 15\% of each other on about half of the 15 stateful queries and within 3.3$\times$ on all. The set-aside probes sent a fifth of the stateful jobs back to Stage~5, and each then passed.

\subsection{Case study: one query, end to end}
\label{sec:eval-case}
To make the aggregate results concrete, we follow Nexmark's q20, the running example (Example~\ref{ex:join}, Figure~\ref{fig:idea}), through the pipeline. Stock Flink keeps every bid and every auction of the category forever, 19.4\,GB at 150 million events. Both attempts took the path of Section~\ref{sec:pipeline}'s walk-through, and Stage~4 predicted their state within 10\% before any code existed. Both keep about 1\,GB, which grows linearly with the stream because the job must remember every identifier it has seen (Figure~\ref{fig:growth}), and cost 63 and 73 CPU seconds against stock Flink's 2{,}054, gains of 33$\times$ and 28$\times$. On the fault-injected streams that repeat an auction identifier, the guard sets the repeat aside and the output stays exact on the admitted input; the one-prompt agent's job, which logs a repeated identifier and joins it anyway, gives a wrong answer on both.

\subsection{Where the gain comes from}
\label{sec:eval-state}
The gain has two sources, SLIM operators and SLIM state (Section~\ref{sec:overview}). Neither leaving SQL nor a faster state backend explains it; the state the jobs remove and the operators written for that state do.

\begin{figure}[t]
\centering
\includegraphics[width=\columnwidth]{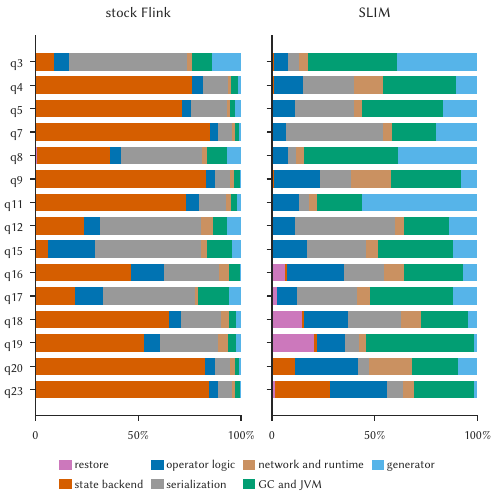}
\caption{Stock Flink spends most of its CPU in the state backend, SLIM's jobs little: the share of one TaskManager's CPU samples over the whole measured job, restore included, by component, for stock Flink and SLIM's first attempt. Restore counts the samples inside the frames that rebuild state from the checkpoint; it is largest for SLIM's q16, q18 and q19 (7--20\%). SLIM's q20 and q23 keep part of their state in the backend.}
\label{fig:profile}
\end{figure}

\paragraph{Not from Leaving SQL\@.}
A plain DataStream translation of the stock plan gains only 1.6$\times$ on the stateful queries. On the stateless queries, where operators are all a job can change, SLIM operators alone are worth a single-digit factor (Section~\ref{sec:eval-main}). There, most of stock Flink's cost is copying records between operators and its generic handling of rows, and typed code brings even the queries that evaluate string functions down to about the cost of passing records through.

\paragraph{Not from a Faster Backend Alone.}
The in-memory HashMap backend gains up to 6.2$\times$ where state is small, but at most 1.2$\times$ where it is large, and it does not fit Nexmark's 8\,GB TaskManagers on some queries; it still keeps all of the stock plan's state. The profiles show the difference (Figure~\ref{fig:profile}): in stock Flink the state backend takes 47--85\% of the CPU on the queries with large state, in SLIM's jobs mostly under 2\%.

\paragraph{From the State the Analysis Removes.}
The queries whose jobs keep less than a tenth of stock Flink's state gain 40$\times$ in geometric mean, the others 15$\times$, and the gain ranks with the ratio of stock Flink's state to the job's (Spearman $\rho = 0.66$), not with stock Flink's state alone. Part of the gain needs no invariant: when Stage~2 may declare none, the pipeline's jobs on ten queries still gain 24$\times$, against 38$\times$ with the full grammar in the same blocks; but on three of the queries the jobs still rely on an invariant, now unguarded, and give wrong answers when it breaks \apxp{app:invariants}. Ladders that build six jobs one technique at a time agree: operators, summaries and operator-owned state each contribute, and none explains the gain alone \apxp[Figure]{fig:ladder}.

\begin{figure}[t]
\centering
\includegraphics[width=\columnwidth]{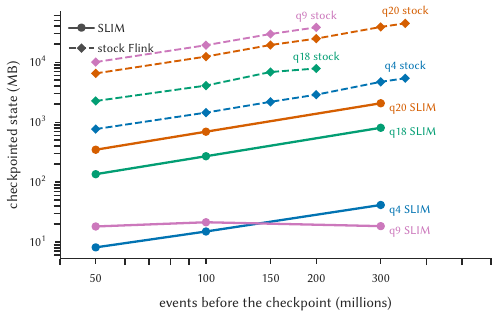}
\caption{SLIM's state stays flat on a time-closable query under bounded disorder (q9) and grows with the stream on the others, for three reasons: its guard's record of evicted identifiers, about two bytes per closed auction (q4), no invariant that bounds it (q18), and an answer that needs every identifier seen (q20); it stays far below stock Flink's in every case: checkpointed state against the number of events before the checkpoint, for one SLIM attempt per query (solid) and for stock Flink (dashed, same colors; log-log). Stock Flink's last points are its checkpoints at the end of the measured events (200 and 350\,M, after the 150 and 300\,M warm-ups).}
\label{fig:growth}
\end{figure}

\paragraph{The Analysis Predicts the State.}
\label{sec:eval-predict}
Stage~4 predicts each job's state before any code exists, and the prediction ranks the state the jobs keep (Spearman 0.87). On about half of the queries, the jobs keep state within a factor of ten of the estimate of Theorem~\ref{thm:entropy}'s bound, all far below stock Flink's \apxp[Figure]{fig:bounds}. As Proposition~\ref{prop:live} predicts, a time-closable job under bounded disorder keeps only live state however long the stream (Figure~\ref{fig:growth}); where a job's state grows, the analysis says why \apxp{app:setup}.

\paragraph{Latency and Checkpointing.}
With exactly-once output, a result is visible only once its checkpoint commits, so a job's latency is bounded by how often it can checkpoint. On q9 and q20, SLIM's small checkpoints sustain a 5$\times$ shorter interval than stock Flink's, and its results become visible 5$\times$ sooner. Over two hours at a fixed rate, with Kafka in and out, stock Flink falls behind on both queries while SLIM's jobs keep the rate on under one core, with 6--8$\times$ less CPU per event, Kafka included \apxp{app:latency}.

\subsection{Safety: the jobs stay exact on the admitted input when an invariant breaks}
\label{sec:eval-reliable}

A gain matters only if the job stays exact, so we now test what happens when the data break the invariants it relies on.

\paragraph{Acceptance.}
Every job SLIM produced passes the acceptance test wherever it applies, both pause tests of the stateful jobs included. No guard fires on valid input: every record set aside on the fault-injected streams below was an injected one, so there was no false alarm. Outside the fixed source and sink, every savepoint holds only keyed state, which rescales correctly.

\paragraph{Fault-Injected Streams.}
None of the 30 stateful jobs gave a wrong answer on any of their 118 fault-injected streams: a guard fired on about half of them, and the output was exact on the admitted input, as Theorem~\ref{thm:stop} requires; on the rest the job tolerates the violation and stays exact. Further streams test the cases where a mistake would be silent, and realistic rates of duplicates; the output stays exact on the admitted input on all of them. The agent never sees these streams (Section~\ref{sec:pipeline}).

\paragraph{Without the Structure.}
\label{sec:eval-vs}
The one-prompt agent, which lacks SLIM's stages, checks and fixed source and sink, gains as much (25$\times$), but nothing outside the agent checks its jobs. Of its 15 stateful jobs, 9 rely on an assumption about the data that nothing checks; three of its windowed jobs close all open windows once the input pauses and lose the records that follow; and on our fault-injected streams three give wrong answers where stock Flink is exact, each at the assumption its code makes \apxp[Figure]{fig:safety}, as Corollary~\ref{cor:price} predicts for a job that keeps less than the generic state without guarding what it relies on. By the rule we apply to tunings, a job that is not shown exact does not count, however fast it is. SLIM's jobs contain none of these shortcuts, because a check rules out each \apxp{app:setup}.

Safety costs speed only where a faster job would be wrong: on three queries, the fastest jobs the agent wrote give wrong answers on the set-aside probes, and the safe jobs are 1.6--2.3$\times$ slower than them. Every SLIM job passes the probes.

\subsection{Beyond Nexmark}
\label{sec:eval-beyond}

The invariants SLIM relies on are not artifacts of Nexmark's generator. Bounded disorder is the watermark delay every event-time query already declares, and unique identifiers are what primary keys, event identifiers and order numbers are. No job relies for correctness on the generator's other regularities \apxp{app:setup}. Which queries gain follows from their class (Table~\ref{tab:classes}), which is fixed before any measurement, not from the dataset. We test both claims on a perturbed generator, which removes Nexmark's artifacts, and on a real trace with queries written for this paper, which the model cannot have seen, and check that the method carries over to a third workload, the Yahoo Streaming Benchmark.

\begin{figure}[t]
\centering
\includegraphics[width=\columnwidth]{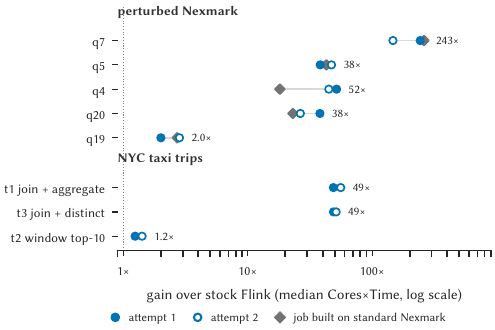}
\caption{Without Nexmark's regularities, the pipeline keeps its correctness invariants and still gains 31$\times$ in geometric mean (2.0--243$\times$); on a real taxi trace, 49--56$\times$ on joins. Gain over stock Flink (median Cores$\times$Time) of both attempts built on that data (label: the first attempt's gain) and, for perturbed Nexmark, of the job built on standard Nexmark, run unchanged.}
\label{fig:beyond}
\end{figure}

\paragraph{Perturbed Nexmark.}
Several regularities of Nexmark's data are artifacts of its generator: dense and increasing identifiers, auctions that receive bids only shortly after they open, hot keys that change every few milliseconds. We changed the generator, for both systems, so that every event is perturbed deterministically and these regularities disappear.
We ran the pipeline twice on five queries chosen before any perturbed result to span the query classes, and measured stock Flink, both attempts and the job built on standard data, run unchanged, in one block per query on a cluster with the perturbed generator. Seeing only perturbed samples, Stage~2 again proposes the correctness invariants, unique identifiers and bounded disorder, which still hold. The jobs gain 31$\times$ in geometric mean (2.0--243$\times$, Figure~\ref{fig:beyond}), and none gave a wrong answer on its fault-injected streams. The jobs built on standard data pass the full acceptance test on the perturbed stream as well, so none depended on the broken regularities for correctness.

\paragraph{A Real Trace.}
New York City's public trip records give a stream without a generator: the yellow-taxi trips of January to September 2015, replayed in event-time order as a pickup and a dropoff event per trip, 221 million events. Its trips are unique, but some last days. We wrote three queries in the classes of Nexmark's stateful ones, as Flink SQL that stock Flink plans as usual: fare and trips per pickup zone over the join of pickups and dropoffs (t1), the ten busiest pickup zones per hour (t2), and the number of distinct dropoff zones per pickup zone and day over the join (t3).
The pipeline ran unchanged except for the stream's schema. On both join queries, the profiler confirmed that pickups and dropoffs are unique, and the jobs gain 49--56$\times$: stock Flink keeps every pickup and dropoff forever, the jobs only the pickups whose dropoff has not arrived, as the class of a join with a unique side predicts (Table~\ref{tab:classes}). The windowed query gains 1.2--1.4$\times$, because its stock plan already bounds its state. Both systems here decode JSON from Kafka, which Nexmark's in-job generator spares them: the gains from state survive real input, while those from operators shrink, so Nexmark's stateless gains are upper bounds for jobs that read and write Kafka. Every job is exact on the admitted input on every set-aside probe. Replayed in drop-off order, where a pickup arrives as late as its trip lasts, pickups counted per zone and minute show the trade: the query's own watermark delay sets aside about a third of them; with an allowed lateness (Section~\ref{sec:guards}) of one day, the job sets aside 53 of 20 million and still keeps 29$\times$ less state than stock Flink \apxp[Figure]{fig:lateness}.

\paragraph{A Third Workload.}
The Yahoo Streaming Benchmark~\cite{chintapalli2016ysb} has one query: per advertising campaign, the number of ad views in each 10-second window, where an ad's campaign is read from a table. We fixed it as the benchmark specifies before any result and ran it under Nexmark's procedure and metric on one machine. Here too, the pipeline ran unchanged except for the schema. Both attempts passed every stage's check, stayed exact on the admitted input on their fault-injected streams, and use 5.1--5.2$\times$ less CPU than stock Flink. The query's state is bounded by its windows, so the gain comes from SLIM's operators alone (Table~\ref{tab:classes}).

\subsection{Cost of synthesis}
\label{sec:eval-cost}

A run of the pipeline, its set-aside probes included, has an LLM cost of \$0.91--16.07 (median \$3.01) and takes a median of 47 minutes. At this cost, a job can be resynthesized when its query changes or its guards keep firing. The one-off cost pays back quickly on a busy stream. At the reference machines' on-demand price, about \$0.05 per vCPU-hour, q20's job saves about 40 vCPUs at a million events per second, so a run's full cost, LLM and machines, is recovered in about two hours, and at ten thousand events per second in about a week. A query with a small gain on a slow stream may never recover it.

\paragraph{Model Independence.}
The checks do not depend on the model that wrote an artifact, so they apply unchanged to another model. We ran the pipeline with the smaller and cheaper Claude Sonnet~5.5 in place of Opus, with the same briefs and dollar budgets, on one query per class (two attempts each). Its jobs are as fast as Opus's, 18.5$\times$ against 18.6$\times$ in geometric mean on the same queries, measured in the same blocks, and pass the same checks, the set-aside probes included.

\section{Related Work}
\label{sec:related}

\paragraph{State Management in Stream Processors.}
Work on stream-processor state improves where state lives and how it is reached, but keeps it in a generic key-value or window form. Flink keeps operator state in a pluggable keyed backend (historically RocksDB) made fault tolerant by consistent snapshots~\cite{carbone2017flink}; Flink~2.0 moves it to remote storage with ForSt, a disaggregated LSM successor to RocksDB~\cite{mei2025flink2}, and Keyed Prefetching hides access latency~\cite{zapridou2026prefetch}. Other work specializes the store per operator workload~\cite{kalavri2020workload,asyabi2022gadget,lee2023flowkv}, makes very large state migratable and elastic~\cite{delmonte2020rhino,hoffmann2019megaphone,zhang2026fugue}, or designs window aggregation structures~\cite{traub2019slicing,tangwongsan2019fiba}. None derives the state layout from the query and the invariants of its data~\cite{fragkoulis2024survey}. Load shedding drops records under overload~\cite{tatbul2003shedding}, and sketches, mergeable summaries among them~\cite{agarwal2012mergeable}, escape the state an exact answer needs by relaxing the answer: they approximate it on every input. SLIM escapes it by restricting the input instead, exact on the streams that keep a guarded invariant, setting aside and reporting the rest; a query that tolerates error could combine both.

\paragraph{Constraints and Their Violations.}
Semantic query optimization rewrites queries using integrity constraints~\cite{chakravarthy1990sqo}, and data profiling discovers such constraints, unique columns among them, in the data~\cite{abedjan2015profiling}; Stage~2 is a small instance of the latter whose findings guards then enforce. Static analysis characterizes which continuous queries can be evaluated in bounded memory~\cite{arasu2004memory}, and update patterns tell a stream processor which results can expire~\cite{golab2005update}. Punctuations let a source declare that no more records will match a predicate~\cite{tucker2003punctuation}, watermarks bound how long window state is retained~\cite{akidau2015dataflow,li2008ooo,begoli2019onesql}, also for stream-stream joins in Spark~\cite{armbrust2018structured}, heralds carry declared constraints to a run-time optimizer~\cite{ding2011herald}, and k-Mon monitors k-constraints to shrink join state~\cite{babu2004kconstraints}. These analyses decide which queries run in bounded memory, or shrink state with fixed operators under declared constraints; SLIM instead computes a bound per query under guarded invariants and makes it an object the pipeline checks. These works also differ in what happens when a property fails. Punctuations and heralds are trusted, as Flink SQL's primary keys are, so a violation yields a silently wrong answer; watermarks bound lateness and drop what arrives later~\cite{akidau2015dataflow,li2008ooo}; k-Mon monitors its constraints and adapts to the data~\cite{babu2004kconstraints}. SLIM checks every invariant it relies on, extends the watermark's treatment from windows to every operator, and reports each record it sets aside.

\paragraph{Adaptivity.}
Adaptive query processing re-plans running queries from observed statistics~\cite{zhu2004migration,mai2018chi}, and batch engines re-optimize between stages. A stream has no stages, and statistics, unlike guarded invariants, cannot justify dropping state.

\paragraph{Compiled and Specialized Stream Processing.}
Hand-written and compiled stream engines have long shown large gaps to general-purpose stream processors~\cite{zeuch2019analyzing,theodorakis2020lightsaber,jayarajan2023tilt}. Grizzly compiles queries and specializes them to observed data behind guards~\cite{grulich2020grizzly}; its successors compile per query~\cite{grulich2024nautilus,schubert2026nebulastream}, and Scabbard adds fault tolerance in a single-node engine~\cite{theodorakis2022scabbard}. Tuplex compiles a fast path specialized to sample data with a general fallback~\cite{spiegelberg2021tuplex}. All of these follow speculative optimization in JIT compilers, which specialize code behind guards and deoptimize on a violation~\cite{holzle1992deopt,wurthinger2017truffle}; SLIM's jobs specialize their state as well and, since dropped state cannot be rebuilt in place, set the violating record aside instead of deoptimizing. Progressive optimization likewise checks an optimizer's estimates at run time and re-optimizes when one fails~\cite{markl2004pop}; a SLIM guard instead protects an invariant the job's state depends on. Within Flink, StreamFusion replaces covered SQL plans with native operators while keeping checkpoints~\cite{streamfusion2026}, and vendor engines report large gains from vectorized native operators~\cite{alibaba2025flash,ververica2025verax}.

\paragraph{Incremental View Maintenance.}
IVM compilers derive specialized maintenance code and data structures from the query~\cite{koch2014dbtoaster,budiu2023dbsp}, and streaming databases built on incremental maintenance plan the same way; differential dataflow compacts its arrangements as time advances~\cite{mcsherry2020arrangements}. Feldera, built on DBSP, discards the state of joins and aggregates once a timestamp column with a declared lateness, or a monotone function of it in a grouping, has passed, and drops inputs later than that lateness~\cite{feldera2025lateness}; Materialize retracts records once a temporal filter written into the query stops holding~\cite{materialize2025temporal}. SLIM derives such bounds per key also from a field the records carry (an auction's expiry), combines them with invariants such as uniqueness, and guards each one, reporting every record it sets aside. Without such bounds, a join's maintenance state must still hold every input that a future change could match, which is the general state SLIM's jobs avoid.

\paragraph{Synthesis of Aggregations.}
Program synthesis derives data-parallel aggregations and the merges that combine their partial results~\cite{smith2016mapreduce,farzan2017divide,ahmad2018casper}. Stage~3's summaries are such homomorphisms, written by an agent and checked by property tests rather than derived and verified.

\paragraph{LLM-Synthesized Data Systems.}
Coding agents synthesize whole database engines for one workload~\cite{wehrstein2026bespokeolap,lao2026gendb,liu2026jitskit}, with growing attention to verifying the result~\cite{lao2026gendbv}, and accelerators that plug into a database, which JetStream generates with machine-checked proofs that their answers are correct~\cite{balasingam2026jetstream}. SLIM's jobs are tested rather than verified: its theorems hold for a job that implements its plan and guards, which the pipeline checks but does not prove (Table~\ref{tab:rests}); verifying a streaming job, with its state, checkpoints and rescaling, is future work. Agents and evolutionary search optimize systems code against a measurable objective~\cite{cheng2025adrs,novikov2025alphaevolve}, and AI-evolved code can fail on inputs outside those it was evaluated on~\cite{zhou2026aichilles}. In streaming, Samsāra selects reduction operators from a catalog for inference-bound queries~\cite{santos2026samsara} and BitsEvolve evolves stateless per-tenant aggregation code~\cite{chen2026bitsevolve}. None synthesizes the operators and state of a stream processor's job, or keeps synthesized state consistent across checkpoints, restores and rescaling.

\paragraph{Correctness of Streaming Code.}
Equivalence of data-parallel programs with aggregation is undecidable in general~\cite{grossman2017spark}, which motivates testing against exact answers. Differential testing compares streaming implementations~\cite{kallas2020diffstream}; agent-built pipelines are often wrong under late, out-of-order or replayed input~\cite{kothari2026arrivalbench}, and stock stream processors have wrong-result bugs~\cite{tahir2024pgval,wu2026holey}. Our acceptance test checks jobs against exact answers under replay and restore.

\section{Conclusion}

Stream processors plan continuous queries without data, so for the query's lifetime they keep the most general state and run generic operators. An LLM agent structured around what a query must keep writes guarded jobs that keep far less state than the stock plan, inside an unmodified stream processor; on the stateful Nexmark queries they use 25$\times$ less CPU and are exact on the admitted input on every fault-injected stream. Keeping less state means relying on the data, as watermarks already do for windows; SLIM's jobs make that reliance a contract they check on every record. We discuss limitations in \apx{app:limits}. Open problems include verifying the jobs, taking over a running query by converting its state~\cite{wang2022fries,mao2021trisk}, recovering in place from violations, and sharing state across queries.

\bibliographystyle{ACM-Reference-Format}
\bibliography{references}

\appendixstart
\appendix

\section{Setup Details}
\label{app:setup}

\paragraph{Reference Configuration.}
We run Nexmark~\cite{nexmark2025flink} at commit 6b3646c with Flink~2.3.0 and its \texttt{config\_v2.yaml} unchanged in every setting that affects execution: eight TaskManagers of 8\,GB with one slot each, parallelism eight, the ForSt state backend, and incremental exactly-once checkpoints every 30 seconds, without any state-backend tuning. Stock Flink runs each query as Nexmark distributes it, including its mini-batch and split-distinct settings. Nexmark's reference hardware is four machines of 16 cores; we use four AWS m7i.4xlarge instances (16 vCPUs, 64\,GB), two TaskManagers per machine, with EBS volumes instead of local SSDs. Each 64\,GB host allocates 16\,GB to its two 8\,GB TaskManagers, leaving roughly 48\,GB per host for the Linux page cache; even the largest stock state (47.2\,GB across four hosts, or about 11.8\,GB per host) fits in the host page cache, so we do not expect EBS I/O latency to be the bottleneck. Checkpoints go to HDFS with a DataNode on every machine. Nexmark defines 24 queries; it omits q6 itself, and we exclude q13, whose processing-time lookup join on a file table cannot run on Flink~2.3 as distributed.

\paragraph{Procedure (Nexmark's V2).}
The generator emits 150 million events as fast as the job consumes them; the runner triggers a checkpoint, cancels the job and restores it from the checkpoint; the restored job processes 50 million further events, which are measured. Generated jobs are submitted by a runner that copies this procedure step by step and differs only in submitting a JAR instead of SQL; they read from the same generator, wrapped in a source that stops at the same event counts. The generator alone costs about 6 CPU seconds, and the pass-through job of the speed check (Section~\ref{sec:pipeline}) about 14. Both systems receive the same source watermarks and fire windows at the same event-time thresholds (Section~\ref{sec:semantics}), so both emit each windowed result at the same point in event time. The plain DataStream translation keeps Flink-managed state and one timer per key.

\paragraph{Deviations.}
All apply equally to both systems. (1)~Nexmark's metric reporter records nothing for jobs that finish within its 10-second delay; we sample every second without delay. (2)~Restoring from the warm-up checkpoint requires that the checkpoint be retained on cancellation, which \texttt{config\_v2.yaml} does not set. (3)~Nexmark's discarding sink never reads the fields of Flink's lazily deserialized rows; both systems instead write to a sink that reads every field and then discards it.

\begin{figure}[t]
\centering
\includegraphics[width=\columnwidth]{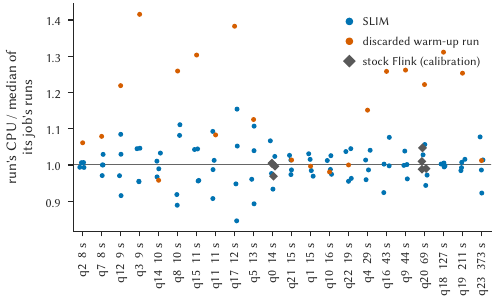}
\caption{Measured runs stay within about 15\% of their median on short jobs and about 8\% on long ones: every measured run of SLIM's jobs on SLIM's clusters over the median of its job's runs, per query (ordered by that median, labelled in CPU seconds), and the discarded warm-up run that starts each block after Flink's restart, which costs up to 1.4 times as much; diamonds: the clusters' stock calibration runs.}
\label{fig:runstrip}
\end{figure}

\paragraph{Calibration and Measurement.}
Our Cores$\times$Time for stock Flink is 0.63--0.73 of the values Nexmark publishes. The baselines (stock, tuned, plain and the one-prompt agent) were measured on one cluster, in one interleaved block per query. SLIM's jobs were measured on three further clusters of four new machines each, each query's block on one of them; the HashMap arm ran on another, in stock--HashMap--HashMap--stock blocks, and is reported as stock on the first cluster times the HashMap/stock ratio of its block. Every gain of SLIM's jobs is therefore a ratio across clusters, stock on the first over the job on its own. On each new cluster we first re-measured stock q0 and q20: on SLIM's three clusters they cost +1.1\% and $-$0.7\%, +1.9\% and +1.3\%, and $-$1.6\% and $-$0.9\%, within 2\% either way, so the cross-cluster ratio moves no gain by more than 2\%; on the HashMap arm's, +6.2\% and +7.1\%. Every block of SLIM's jobs restarts Flink, runs one discarded warm-up job, and then the attempts interleaved 1--2--2--1: the first job after a restart costs SLIM's short jobs up to 1.4 times as much as later ones (Figure~\ref{fig:runstrip}). Most generated jobs finish the measured events in 2--4 seconds, below the resolution of Nexmark's reporter, so we measure Cores$\times$Time exactly: the cumulative CPU time of all TaskManager processes and their children from \texttt{/proc} at the start and the end of the measured job; where both methods produce a value, they agree within 2--9\%. On a deterministic copy of Nexmark's generator, the output of SLIM's jobs on the measured runs equals stock Flink's on every query but q12, the same row count and an order-independent hash of every row; q12's processing-time windows make its output depend on timing, so no two runs of it agree.

\paragraph{Orchestration, Perturbed Data and the Trace.}
Stages 1--4 have budgets of 15 minutes and \$2.50 each, Stage~5 of 45 minutes and \$8; the agent is Claude Code with Claude Opus~5.5. The pipeline runs on one m7i.4xlarge with one 32\,GB TaskManager of eight slots, enough for the largest tested parallelism, and a local Kafka broker for the acceptance test; the speed check's further rounds submit the job to a reference cluster. The perturbed generator is a patch of Nexmark's generator applied to every event, deterministically from the event's identifier, so all splits, both systems and the recorded samples see the same stream. The trace is converted from the public parquet files into JSON events ordered by event time and replayed from a four-partition Kafka topic; the acceptance test uses its first five million events, and each attempt is measured on one m7i.4xlarge as stock, generated, generated, stock, with Nexmark's metric over events 150--200 million. On the trace, the speed check runs on the agent's own machine against the trace's own pass-through job, a job that only decodes the trace.

\paragraph{Why the Speed Check Ends on the Reference Cluster.}
A check on the agent's own machine, benchmarked from an empty start, ranks most jobs as the reference cluster does, but it never pays the restore from the warm-up checkpoint, which is a large share of the measured cost of jobs with large operator-owned state, and so underestimates exactly those jobs. The pipeline's in-run check still uses the agent's machine, and the reference cluster then gives up to two further sessions to the jobs it measures above the target, so the jobs that stay above the target in Figure~\ref{fig:teaser} have used them all.

\begin{figure}[t]
\centering
\includegraphics[width=\columnwidth]{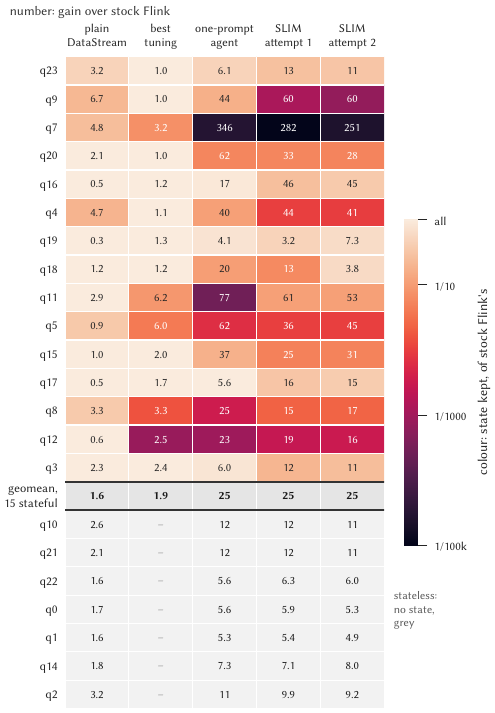}
\caption{Only bespoke jobs close the gap, and their gains follow the state they eliminate: per Nexmark query (rows by stock Flink's cost) and job (columns: the plain DataStream translation, the fastest tuning that passes the acceptance test, the one-prompt agent and both SLIM attempts), the gain over stock Flink (number) and the fraction of stock Flink's state at 150\,M events that the job keeps (color; job state floored at 1\,kB). Stateful queries first, then their geometric means, then the stateless queries (grey: no state to compare); --: not shown; object reuse on the stateless queries is in Table~\ref{tab:tuned}.}
\label{fig:gainmap}
\end{figure}

\paragraph{Per-Query Gains and State.}
Figure~\ref{fig:gainmap} gives, per query, the gains and the share of state kept that Figure~\ref{fig:aggregate} aggregates.

\begin{figure}[t]
\centering
\includegraphics[width=\columnwidth]{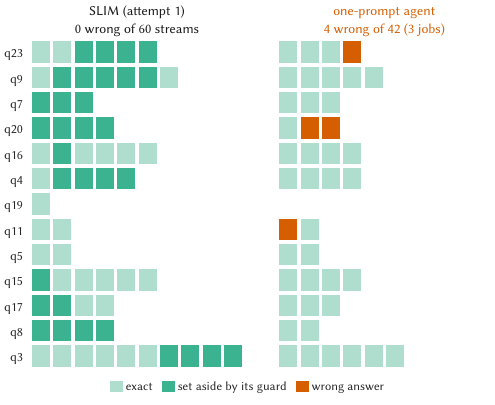}
\caption{Without the structure, jobs give wrong answers on broken invariants: every fault-injected stream of SLIM's first attempt (one cell per stream), with the verdict of SLIM's job (left; set aside: its guard set the injected record aside and the output is exact on the admitted input), and every fault-injected stream of the one-prompt agent's job for the same query, with its verdict (right). Queries without a counted stream are omitted.}
\label{fig:safety}
\end{figure}

\begin{figure}[t]
\centering
\includegraphics[width=\columnwidth]{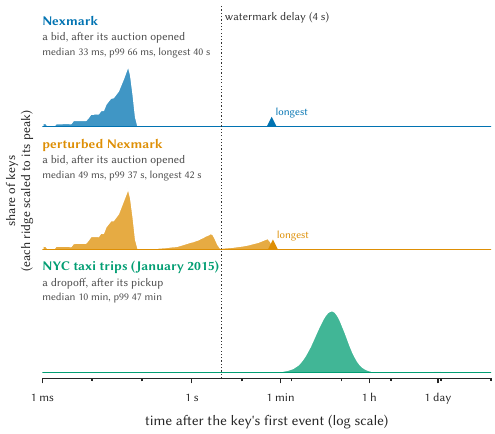}
\caption{Keys in real data stay open far longer than in Nexmark: how long after a key's first event its events keep arriving, for Nexmark and perturbed Nexmark (a bid after its auction opened) and for the taxi trace (a dropoff after its pickup, every trip of January 2015), log scale; dotted: the four-second watermark delay; triangles: the longest lifetime. In perturbed Nexmark, bids to old and to evergreen auctions add long tails.}
\label{fig:lifetimes}
\end{figure}

\begin{figure}[t]
\centering
\includegraphics[width=\columnwidth]{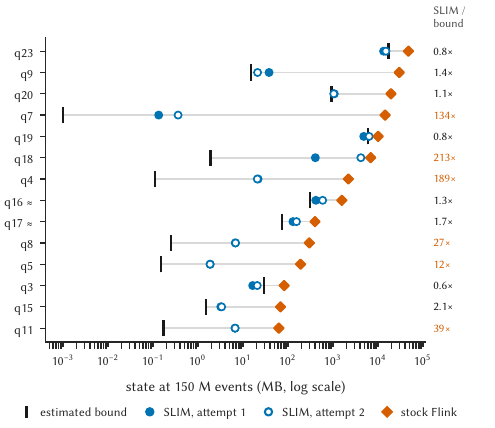}
\caption{SLIM's jobs keep state far below stock Flink's and within a decade of the estimated bound on 8 of the 14 queries: per stateful query (rows by stock Flink's state; the processing-time windowed query is not shown), the estimated bound of Theorem~\ref{thm:entropy} at 150\,M events against the checkpointed state of both SLIM attempts and of stock Flink (log scale). $\approx$: estimated from a model of the attribute distributions rather than from the generator replay.}
\label{fig:bounds}
\end{figure}

\paragraph{Further Results.}
Table~\ref{tab:main} gives every stateful query's numbers: its invariants, fault-injected streams, CPU for every system and state. Figure~\ref{fig:safety} gives the verdict of every fault-injected stream of SLIM's first attempts next to the one-prompt agent's (Section~\ref{sec:eval-vs}), Figure~\ref{fig:lifetimes} how long keys stay open in Nexmark and in the taxi trace (Section~\ref{sec:eval-beyond}), and Figure~\ref{fig:bounds} the state of every job against the estimate of the bound (Section~\ref{sec:eval-predict}): a job that encodes attributes jointly can sit below the estimate (Section~\ref{sec:bound}), as five of the 28 jobs shown do, by 12--44\%.

\begin{table*}[t]
\caption{Stateful Nexmark queries: both SLIM attempts give no wrong answer on any fault-injected stream and use 3.2--282$\times$ less CPU than stock Flink (bottom row: geometric means). Plan: F keeps items forever, W bounds them by windows. Invariants, first~$\cdot$~second attempt: U unique identifiers, D bounded disorder. s/t: fault-injected streams of both attempts on which the guard set the injected record aside / the job tolerated the violation; the output was exact on the admitted input on all. Gain: per attempt; the text's 25$\times$ is the geometric mean over both attempts' 30 jobs. Other jobs: one-prompt agent, plain DataStream translation, fastest tuning that passes the acceptance test. State: at 150\,M events. Figure~\ref{fig:aggregate} gives the aggregates of the tuned arm and of state, left blank in the bottom row.}
\label{tab:main}
\footnotesize
\setlength{\tabcolsep}{3pt}
\begin{tabular}{lcllrrrrrrrrrrr}
\toprule
& & & \textbf{Fault} & \multicolumn{3}{c}{\textbf{Cores$\times$Time (s)}} & \multicolumn{2}{c}{\textbf{Gain}} & \multicolumn{3}{c}{\textbf{Other jobs (s)}} & \multicolumn{3}{c}{\textbf{State (MB)}} \\
\cmidrule(lr){5-7} \cmidrule(lr){8-9} \cmidrule(lr){10-12} \cmidrule(lr){13-15}
\textbf{Query} & \textbf{Plan} & \textbf{Invariants} & \textbf{s/t} & \textbf{Stock} & \textbf{SLIM 1} & \textbf{SLIM 2} & \textbf{SLIM 1} & \textbf{SLIM 2} & \textbf{One-pr.} & \textbf{Plain} & \textbf{Tuned} & \textbf{Stock} & \textbf{SLIM 1} & \textbf{SLIM 2} \\
\midrule
q3 & F & U $\cdot$ U & 8/8 & 104 & 8.9 & 9.8 & 11.7$\times$ & 10.7$\times$ & 17.3 & 45.5 & 43.4 & 82 & 16 & 21 \\
q4 & F & D,U $\cdot$ D,U & 7/3 & 1{,}202 & 27.1 & 29.3 & 44.3$\times$ & 41.0$\times$ & 30.2 & 255 & 1{,}058 & 2{,}183 & 22 & 21 \\
q5 & W & -- $\cdot$ -- & 0/4 & 502 & 13.9 & 11.2 & 36.0$\times$ & 44.8$\times$ & 8.1 & 568 & 84.3 & 190 & 2 & 2 \\
q7 & F & D $\cdot$ D & 3/3 & 2{,}145 & 7.6 & 8.6 & 282$\times$ & 251$\times$ & 6.2 & 451 & 677 & 14{,}362 & $<$1 & $<$1 \\
q8 & W & U $\cdot$ U & 8/2 & 164 & 10.8 & 9.8 & 15.2$\times$ & 16.8$\times$ & 6.6 & 49.1 & 50.1 & 296 & 7 & 7 \\
q9 & F & D,U $\cdot$ D,U & 10/4 & 2{,}638 & 44.3 & 44.0 & 59.5$\times$ & 60.0$\times$ & 60.2 & 393 & 2{,}592 & 29{,}552 & 38 & 21 \\
q11 & W & -- $\cdot$ -- & 0/4 & 626 & 10.2 & 11.8 & 61.1$\times$ & 53.3$\times$ & 8.2 & 219 & 101 & 63 & 7 & 7 \\
q12 & W & -- $\cdot$ -- & 0/1 & 162 & 8.4 & 10.1 & 19.2$\times$ & 16.2$\times$ & 7.0 & 264 & 63.9 & 53 & $<$1 & $<$1 \\
q15 & F & D $\cdot$ D & 3/7 & 325 & 12.8 & 10.6 & 25.3$\times$ & 30.8$\times$ & 8.8 & 332 & 161 & 68 & 3 & 3 \\
q16 & F & D $\cdot$ D & 2/10 & 2{,}019 & 44.0 & 45.3 & 45.9$\times$ & 44.5$\times$ & 120 & 3{,}875 & 1{,}707 & 1{,}563 & 414 & 578 \\
q17 & F & D $\cdot$ D & 3/5 & 186 & 11.4 & 12.6 & 16.3$\times$ & 14.7$\times$ & 33.2 & 369 & 108 & 397 & 129 & 154 \\
q18 & F & -- $\cdot$ -- & 0/2 & 749 & 59.0 & 195 & 12.7$\times$ & 3.8$\times$ & 38.3 & 634 & 604 & 6{,}859 & 404 & 4{,}144 \\
q19 & F & -- $\cdot$ -- & 0/2 & 934 & 294 & 128 & 3.2$\times$ & 7.3$\times$ & 230 & 3{,}246 & 697 & 10{,}020 & 4{,}812 & 6{,}326 \\
q20 & F & U $\cdot$ U & 8/0 & 2{,}054 & 62.9 & 73.2 & 32.7$\times$ & 28.1$\times$ & 33.2 & 981 & 1{,}983 & 19{,}385 & 1{,}064 & 1{,}036 \\
q23 & F & U $\cdot$ U & 8/3 & 4{,}246 & 334 & 391 & 12.7$\times$ & 10.8$\times$ & 698 & 1{,}317 & 4{,}088 & 47{,}231 & 13{,}269 & 14{,}910 \\
\midrule
geomean & & & & 696 & 27.5 & 28.3 & 25$\times$ & 25$\times$ & 27.6 & 438 & & & & \\
\bottomrule
\end{tabular}
\end{table*}

\paragraph{The Checkpoint Helper.}
The helper keeps a dirty mark per entry of operator-owned state. At each checkpoint barrier it appends the changed entries of every key group, and deletes the evicted ones, in Flink-managed state, which ForSt uploads incrementally; once a key group's log reaches the size of its base, the helper merges the two into a new base. On restore it rebuilds the heap structures from the bases and logs of the key groups it receives, at any parallelism.

\paragraph{Where the Gain Comes From, in Detail.}
The plain DataStream translation gains 0.29--6.7$\times$ on the stateful queries and is slower than stock Flink on six of them, all aggregations, and 2.0$\times$ on the stateless ones. On q0, which only passes bids through, object reuse removes more than half of stock Flink's CPU, the copying of records between operators, and SLIM's job then costs about what the pass-through job does; the rest of stock Flink's cost is its generic handling of rows. The queries that evaluate string functions, date formatting in q10 and regular expressions in q21, cost stock Flink more than twice as much as q0 and gain the most (11--12$\times$), because typed code brings them down to about the same floor. The HashMap backend does not fit on four of the 13 stateful queries it was tried on (all but q9 and q23). In SLIM's jobs, the state backend's share exceeds 2\% only on q20 and the many-to-many join q23 (11\% and 27\%), which keep part of their state in the backend; most of what remains, a median 85\%, is the work the pass-through job also does: the generator, serialization, the network and the JVM. As Proposition~\ref{prop:live} prescribes, the time-closable jobs evict what the watermark has passed, in every attempt on the six time-closable queries that are not windows.

\paragraph{Further State Analyses.}
Stage~4's prediction errs high, because Stage~5 may compact the layout Stage~4 chose. Over warm-ups of 50 to 300 million events (Figure~\ref{fig:growth}), q9's second job's state stays at about 20\,MB. q4's live payload, its open auctions and a few seconds of bids, stays bounded, and its state grows from 8 to 42\,MB with its uniqueness guard's record of evicted auction identifiers, about two bytes per closed auction, against stock Flink's 2.2\,GB at 150 million events. q18's jobs rely on no correctness invariant and evict nothing, so their state grows with the stream: the first job's from 135 to 806\,MB, still 17$\times$ below stock Flink's at 150 million events. On the windowed queries, part of stock Flink's checkpoint is the state backend's own overhead: the HashMap backend checkpoints the same plan in 0.1--9\% of the space. Measured against that live state instead, the split is sharper (56$\times$ against 17$\times$) though the rank correlation is weaker (0.40, against 0.66). The time-closable queries, a class the analysis fixes before any measurement (Table~\ref{tab:classes}), gain 35$\times$ in geometric mean, the others 13$\times$. Not all of the removed state needs an invariant. The analysis bounds what an exact job must keep even without one, such as a count per window rather than its rows, and the five queries whose jobs rely on no invariant, three windowed queries, the top-$k$ and the keep-last query, gain 17$\times$ in geometric mean, from summaries, pre-aggregation and operator-owned state.

\paragraph{Profiles of Two Stateless Queries.}
Profiled as in Figure~\ref{fig:profile}, stock Flink spends 81\% of q0's CPU copying and serializing rows between operators; object reuse removes most of that copying (79 to 34 CPU seconds in the profiled runs; Table~\ref{tab:tuned} gives the unprofiled medians), and SLIM's job costs 13.5. On q10, copying and serialization take 58\% of stock Flink's CPU and garbage collection 26\%; with object reuse (118 seconds profiled), evaluating the date-formatting expressions takes 56\%, and SLIM's job costs 15.

\paragraph{Memory.}
Sampled every second over each run on q9, q20 and q23, every TaskManager peaks at 7.3--10.8\,GB of resident memory, for stock Flink and for SLIM's jobs alike (65--72\,GB and 68--83\,GB over the eight TaskManagers). The resident memory thus measures the configured budget, not what a job needs: the JVM heap grows to its maximum, and ForSt's managed memory is reserved whether the job keeps megabytes or tens of gigabytes, of which stock Flink holds most on local disk.

\paragraph{Fault-Injected Streams in Detail.}
The profiler confirmed bounded disorder as a correctness invariant on 6 of the 15 stateful queries and unique identifiers on 6, in both attempts; the jobs of three windowed queries, of the top-$k$ and of the keep-last query rely on no invariant. Stage~2 proposed a closing-time bound twice, through the auctions' expiry, and the profiler rejected it, since bids arrive after it; no Nexmark job therefore relies on the closing-time templates, which only their profiler checks, guards' tests and fault streams exercise. No job relies on the performance invariant: the profiler rejected 23 of the 24 \texttt{dense\_increasing} proposals, because Nexmark's identifiers are sparse within each split, and the one job whose proposal held does not use it. The streams are of three kinds; of the first attempts' 60, 43 break a correctness invariant, 6 bring late records to event-time windows, and 11 break a declared performance invariant, mostly one the profiler rejected, which only checks that the job does not depend on it. The streams a job tolerates are the harder test: such a record stays ahead of the operator's watermark, so it cannot reach an evicted key. With $10^{-6}$ to $10^{-3}$ of the events duplicated, the jobs relying on unique identifiers set aside every duplicate that reached their guard and stayed exact on the admitted input, with no false alarm. The probes test what the acceptance test cannot, that a guard runs before the record changes any state: on copies of the recorded stream, a conflicting repeat of a unique key, and a record that arrives behind the watermark or in a day already emitted. Each probe runs three times, since the outcome can depend on the order in which subtasks see records; a failing probe returns to Stage~5 with its verdict and the rows that differ, and the agent can run the probes itself.

\paragraph{Day Boundaries and Conflicting Repeats.}
Two kinds of fault-injected stream test the cases where a mistake would be silent. On the per-day queries, a record late enough to fall behind a day the job has already evicted; of these 12 streams, 8 records were set aside and 4 tolerated. On every job relying on uniqueness, a repeated key whose other fields differ; of these 24 streams, 22 repeats were set aside and 2 dropped by the query itself. Of the 22 streams that repeat a key at the end of its partition (11 of the 24 above, and 11 with the other fields unchanged) with a fresh, on-time timestamp, after the job may have evicted the key, 20 were set aside, one was dropped by the query's own selection (its altered category fails it), and one was kept, with an exact answer. Every output was exact on the admitted input.

\paragraph{Late Records.}
On the event-time-windowed queries, a record behind the watermark may be counted or dropped window by window under Flink's semantics (Section~\ref{sec:semantics}), so the job must produce one of the answers this admits, as stock Flink does.

\paragraph{The One-Prompt Agent's Shortcuts.}
Five joins assume unique identifiers, three windowed jobs close all open windows once the input has been idle for a few seconds, four windowed jobs advance a subtask's watermark on the newest of its partitions rather than the oldest, and one per-key aggregate assumes that bids go only to recent auctions. Of the nine jobs that make such an assumption, three give wrong answers on SLIM's fault-injected streams; the other six pass them, since those streams break the invariants SLIM's jobs declare, not the assumptions these jobs make. Over all 15 queries, SLIM's jobs cost as much as the one-prompt agent's in geometric mean: they are 1.2$\times$ faster on the seven on which stock Flink costs most, and the one-prompt agent's are 1.15$\times$ faster on the others, where both run near the pass-through job's cost. q12, whose processing-time windows no arm can be checked on, counts as Nexmark defines it. SLIM's jobs contain none of the shortcuts, because a check rules out each. The profiler and the fault-injected streams test every declared invariant, the code check and the pause tests catch processing time and windows that close on an idle input, Stage~4's check rejects a lifetime that no confirmed invariant justifies, and the fixed source computes the watermark per split (Section~\ref{sec:semantics}).

\paragraph{Perturbed Nexmark.}
The five perturbed queries are q4, q5, q7, q19 and q20. No job relies for correctness on Nexmark's other regularities, such as auctions receiving bids only shortly after they open or identifiers in known ranges: Stage~4's check rejects any lifetime that no confirmed invariant justifies (Section~\ref{sec:bound}), so these regularities affect only how much live state a job keeps, through the closing delays $\ell$ of Proposition~\ref{prop:live}. The perturbed generator removes them: identifiers go through a mixing bijection, so they stay unique but are no longer dense or ordered; 20\% of events are dated up to three seconds early, within the queries' four-second watermark delay; 0.5\% of bids go to a random earlier auction; and 10\% of bids go to ten auctions and bidders that stay hot for the whole stream. On the 48 fault-injected streams the guards set the injected record aside on 36, with no false alarm. The jobs built on standard data are about as fast on the perturbed stream as the ones built on it on q5, q7 and q19, and slower on q4 and q20; q4's layout is compact for Nexmark's dense identifiers and grows once the perturbation removes them.

\paragraph{The Taxi Trace and YSB\@.}
The trace's trips are unique and, in January 2015, 99\% end within 47 minutes, but some last days. In Nexmark's stream a bid follows its auction's opening by tens of milliseconds, well inside the four-second watermark delay, while a taxi dropoff follows its pickup by a median of 10 minutes in January 2015, with tails of days (Figure~\ref{fig:lifetimes}). On the trace both systems also decode JSON from Kafka, so operator specialization saves less than with Nexmark's in-job generator. On the trace, the fault-injected streams ran in strict mode, the stricter test, since a guard that fires stops the job, and the set-aside probes check the default; on the trace itself no guard fired during the measured runs, and the profiler confirmed every invariant Stage~2 proposed, none a lifetime bound, so the trips that last days did not matter. The set-aside probes ran on the trace as on Nexmark, built from its own fault-injected streams, and every job passes them; the windowed query relies on no invariant.

\begin{figure}[t]
\centering
\includegraphics[width=\columnwidth]{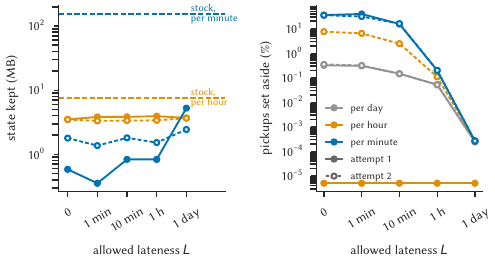}
\caption{Allowed lateness trades records set aside for state: the taxi trace replayed in drop-off order, so that a pickup arrives as late as its trip lasts, and pickups counted per zone per day, hour and minute (the same query at three granularities; at day and hour granularity even stock Flink keeps little state). Left: state SLIM's job keeps (checkpointed, at 150\,M events) against stock Flink's (dashed), which keeps every group; the per-day query (0.2 and 0.7\,MB) lies below the axis. Right: pickups set aside of the 20 million in the first 40 million events. Both attempts per query (dashed: the second). The per-hour query's first job keeps each hour for 30 days past its end, so it sets aside a single pickup at every $L$; its second shows the same trade-off as the other queries. The output is exact on the admitted input at every $L$, in every attempt. Both arms read with Flink's source watermark alignment (10 minutes of drift), so that the replay's partitions stay together in event time; that drift bounds the state from below at small $L$.}
\label{fig:lateness}
\end{figure}

\paragraph{The Second Model.}
The second model ran on q4, q16, q18, q19 and q20. Its jobs and Opus's final ones (Table~\ref{tab:main}) were measured in one block per query on one calibrated cluster, against Table~\ref{tab:main}'s stock. Sonnet's two attempts gain 49.5/49.6$\times$ on q4, 27.0/36.6$\times$ on q16, 24.3/12.6$\times$ on q18, 4.3/1.8$\times$ on q19 and 24.3/33.4$\times$ on q20; Opus's 44.5/44.8$\times$, 45.6/47.8$\times$, 13.2/3.8$\times$, 3.1/7.9$\times$ and 34.2/27.7$\times$. Opus's jobs above the speed check's target also had up to two more rounds on the reference cluster; Sonnet's had none.

\begin{figure}[t]
\centering
\includegraphics[width=\columnwidth]{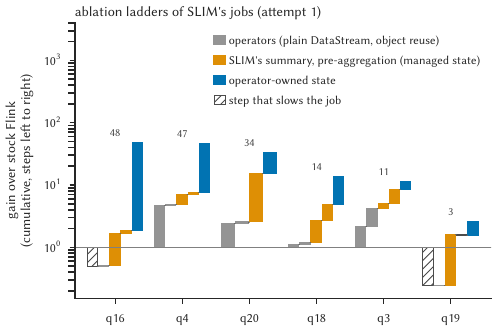}
\caption{No single lever explains the gain: the ablation ladders on SLIM's jobs (first attempt), per query, from stock Flink (1) to the job, one bar per step, left to right in the order applied, each from the gain before the step to the gain after it (log scale), colored by lever; hatched steps slow the job. Totals above the bars, the products of the step factors. Every step passes the acceptance test. Step factors are ratios of medians of two runs, the ladder forward and reversed, on one reference cluster.}
\label{fig:ladder}
\end{figure}

\paragraph{Ablation Ladders.}
Ladders that build six of SLIM's jobs one technique at a time, from the plain DataStream translation to the job, show that operator steps, summaries and operator-owned state each contribute, and none explains the gain alone (Figure~\ref{fig:ladder}). Operator steps that any hand-written job takes (a DataStream translation and object reuse) contribute 1.4$\times$ in geometric mean, SLIM's summaries and pre-aggregation before the shuffle, still in Flink-managed state, 3.5$\times$, and operator-owned state, which lets one timer serve all open keys of a subtask, 3.6$\times$. Every step passes the acceptance test. Ladders on the one-prompt agent's jobs, which use the same techniques, give 2.0$\times$, 3.2$\times$ and 4.3$\times$.

\section{Tuned Stock Flink}
\label{app:tuned}
Each variant is Nexmark's query file with configuration added or the SQL rewritten, run through Nexmark's own procedure in the query's interleaved block. Object reuse stops Flink from copying records between operators. The HashMap backend (with object reuse) keeps state as objects on the heap, with the TaskManagers' managed memory given to the heap; it was not tried on q9 and q23, whose stock state of 30 and 47\,GB exceeds the heap, and completes on nine of the other 13 stateful queries and does not fit on four. State TTL drops state not accessed for 60\,s, an unguarded version of a lifetime, on ten of the eleven queries whose plans keep state forever (all but the maximum per window). The rewrites express the two time-closable joins as interval joins bounded by 60\,s after the auction opens, and a maximum per window as a window join. Every variant runs through the same acceptance test on the 24-partition stream. Both interval-join rewrites fail it, and so do three of the TTL variants: the rewrites approximate the queries, whose auctions stay open until their own expiry rather than for 60\,s. Declaring unique keys (\texttt{PRIMARY KEY \ldots{} NOT ENFORCED}) lets Flink's regular join store one row per key instead of a list, but it still keeps every row, because a later record may still match it; dropping rows needs a guarded invariant together with the query's own clauses, as SLIM's summaries use them. In our runs, declaring the keys left stock Flink's state and cost unchanged. A 60-second TTL in processing time never fires in a test that runs for seconds, so a TTL variant that passes it is not shown to be exact; we report all TTL variants but count none of them (Table~\ref{tab:tuned}, in parentheses).

\begin{table}[h]
\caption{Tuned stock Flink against SLIM (median CPU seconds over 50\,M events; SLIM's jobs on their own clusters, stock and tunings on the baseline cluster, Appendix~\ref{app:setup}). In parentheses: variants that fail the acceptance test or that it cannot exercise (TTL); n/f: the HashMap backend does not fit the 8\,GB TaskManagers; blank: does not apply or not run. Bottom: the stateless queries, where object reuse is the one tuning that applies, stock and reuse measured interleaved in their own block, so their stock differs slightly from the baseline of Figure~\ref{fig:teaser}. StreamF.: StreamFusion on Flink 2.2.1 (Appendix~\ref{app:tuned}); fails: it cannot run the query, counted as stock Flink.}
\label{tab:tuned}
\footnotesize
\setlength{\tabcolsep}{3pt}
\begin{tabular}{lrrrrrrrr}
\toprule
& & \multicolumn{4}{c}{\textbf{Tuned stock Flink}} & & \multicolumn{2}{c}{\textbf{SLIM}} \\
\cmidrule(lr){3-6} \cmidrule(lr){8-9}
\textbf{Query} & \textbf{Stock} & \textbf{Reuse} & \textbf{Heap} & \textbf{TTL} & \textbf{Rewrite} & \textbf{StreamF.} & \textbf{1} & \textbf{2} \\
\midrule
q3 & 104 & 43.4 & 60.6 & (103) &  & 178 & 8.9 & 9.8 \\ %
q4 & 1{,}202 & 1{,}058 & n/f & (906) & (1{,}168) & 1{,}067 & 27.1 & 29.3 \\ %
q5 & 502 & 449 & 84.3 &  &  & fails & 13.9 & 11.2 \\ %
q7 & 2{,}145 & 2{,}048 & n/f &  & 677 & 2{,}213 & 7.6 & 8.6 \\ %
q8 & 164 & 109 & 50.1 &  &  & 170 & 10.8 & 9.8 \\ %
q9 & 2{,}638 & 2{,}592 &  & (1{,}685) & (1{,}640) & 373 & 44.3 & 44.0 \\ %
q11 & 626 & 584 & 101 &  &  & 1{,}366 & 10.2 & 11.8 \\ %
q12 & 162 & 93.8 & 63.9 &  &  & 184 & 8.4 & 10.1 \\ %
q15 & 325 & 161 & 193 & (330) &  & 288 & 12.8 & 10.6 \\ %
q16 & 2{,}019 & 1{,}707 & 2{,}027 & (1{,}701) &  & 1{,}933 & 44.0 & 45.3 \\ %
q17 & 186 & 108 & 134 & (183) &  & 175 & 11.4 & 12.6 \\ %
q18 & 749 & 636 & 604 & (645) &  & 684 & 59.0 & 195 \\ %
q19 & 934 & 697 & n/f & (790) &  & 581 & 294 & 128 \\ %
q20 & 2{,}054 & 1{,}983 & n/f & (1{,}449) &  & 308 & 62.9 & 73.2 \\ %
q23 & 4{,}246 & 4{,}088 &  & (2{,}424) &  & fails & 334 & 391 \\ %
\midrule
q0 & 81.8 & 34.6 & & & & 55.9 & 13.5 & 14.8 \\ %
q1 & 79.8 & 37.2 & & & & 53.3 & 14.6 & 16.1 \\ %
q2 & 75.6 & 32.7 & & & & 62.3 & 7.3 & 8.0 \\ %
q10 & 188 & 124 & & & & 164 & 15.6 & 16.3 \\ %
q14 & 77.5 & 37.2 & & & & 76.9 & 10.7 & 9.5 \\ %
q21 & 173 & 122 & & & & 222 & 14.7 & 15.1 \\ %
q22 & 116 & 63.4 & & & & 85.2 & 18.9 & 20.0 \\ %
\bottomrule
\end{tabular}
\end{table}

\paragraph{StreamFusion.}
StreamFusion~\cite{streamfusion2026} supports Flink 2.2 only, so it runs on Flink 2.2.1 with its own native RocksDB state backend and 1\,GB of task off-heap memory, otherwise under the configuration and procedure of every arm, interleaved with stock Flink 2.2.1 in the same configuration. Three compatibility changes, none to its operators, let it run on our machines. It substitutes native operators on every query but q14, q15 and q16; it fails to plan q5 and runs out of its native memory on q23, which we count as stock Flink. It gains 1.2$\times$ in geometric mean on both the stateful and the stateless queries over stock Flink 2.3.0 (Table~\ref{tab:tuned}), and 1.2$\times$ on both over stock Flink 2.2.1, most on q9 and q20 (6.2$\times$ and 5.7$\times$ over 2.2.1).

\paragraph{State of the Tunings.}
The best tuning keeps less state than stock Flink only on four windowed queries, where its HashMap backend checkpoints the same state more compactly than ForSt, and on one query whose SQL rewrite bounds its state; per-query values are in Figure~\ref{fig:gainmap} (Appendix~\ref{app:setup}).

\section{Acceptance Test}
\label{app:gate}

The acceptance test executes the job on a fixed stream of five million events read from Kafka, and on the same records with every timestamp moved by a whole number of seconds, a multiple of every window size and slide, so that a midnight falls a third of the way into the stream; the fixed stream lies within one calendar day, while the measured runs cross days, so the copy tests that per-day state survives the change of day. It writes its output to Kafka with exactly-once transactions, and compares the committed output with exact answers: once replaying the whole stream, and once each stopping the job with a savepoint halfway through and resuming it at half, double and a non-dividing parallelism (4$\to$2, 4$\to$8, 8$\to$3), with every savepoint inspected for state outside Flink's keyed state, which it accepts only if it is empty at the checkpoint barrier. 

\paragraph{The Oracle.}
The exact answers come from an independent oracle rather than from stock Flink: hand-written batch computations for six queries, and for the others Flink's batch execution of the same SQL, which uses different operators and no state backend; batch execution shares Flink's parser and planner, so it is independent of the stream runtime and state backend, not of the query's translation. We validated the oracle against independent recomputations and against stock Flink, which passes the acceptance test on every query without event-time windows. A query whose windows depend on processing time has no deterministic output, so the test does not apply to it. For queries whose result admits ties, any tied row is accepted. 

\paragraph{Further Checks.}
The source and sink of every generated job are fixed code whose bytecode is verified on every run, and an independent verification rebuilds the job, scans its code for state kept outside Flink, and re-runs the acceptance test. The test stream has 24 partitions, so that every tested parallelism owns whole partitions. Stock Flink passes all three restore tests on the event-time-windowed queries, as SLIM's jobs do. For stateful queries, the pause test writes the recorded stream to a topic in two halves 60 seconds apart while the job reads it, with the job's source bounded at the full stream's offsets; the restore-then-pause test first stops the job with a savepoint after the first half and resumes it at parallelism 2.

\paragraph{Fault-Injected Streams.}
An identifier is repeated right after its first record, and again at the end of the stream with a fresh, on-time timestamp, every time field moved with it, its closing time included, long after the job may have evicted the key; records are delivered $\delta+1$\,s and $\delta+20$\,s behind their partition's newest event, keeping their event time. A late record may be counted in none of its windows, in all, or, when windows overlap, in only the newest $k$, whose end the operator's watermark had not yet passed. A stream on which the broken record reaches neither the answer nor the state tests nothing, so it is drawn again, up to five times, and otherwise not counted.

\section{Effect of Each Invariant}
\label{app:invariants}
We reran the pipeline once per query with Stage~2's grammar restricted to no correctness invariant (and, for q4 and q9, which rely on both, to bounded disorder only and to uniqueness only), everything else unchanged, and measured each accepted job against stock Flink and a run of the full pipeline on the same query, all three in one interleaved block on one cluster (Table~\ref{tab:invariants}). Every restricted run produced a job that passes the acceptance test. Four of the 14 restricted jobs give a wrong answer on streams that break an invariant they were not allowed to declare (q4 with none and with bounded disorder only, q8 and q23 with none; 1, 2, 1 and 2 streams): they rely on it without a guard, which Stage~2's declaration and the guard prevent in the reported jobs. On every other stream the restricted jobs stay exact on the admitted input. With one invariant, q4 gains 69$\times$ (D) and 66$\times$ (U); q9 37$\times$ and 42$\times$. Without invariants, q23's job is cheaper than the reported ones (15$\times$ against 12$\times$), and q4's keeps 24 times their state at nearly the same cost.

\begin{table}[h]
\caption{Gain over stock Flink (CPU over the 50\,M measured events) and state (at 150\,M events), with Stage~2's grammar restricted to no invariant and, from a run of the full pipeline, with the full grammar, measured in the same blocks (attempts 1 and 2 where both were measured); for q4, q9 and q20 the full grammar's jobs differ from Table~\ref{tab:main}'s.}
\label{tab:invariants}
\footnotesize
\setlength{\tabcolsep}{3pt}
\begin{tabular}{llrrrr}
\toprule
& & \multicolumn{2}{c}{\textbf{Gain}} & \multicolumn{2}{c}{\textbf{State (MB)}} \\
\cmidrule(lr){3-4} \cmidrule(lr){5-6}
\textbf{Query} & \textbf{Inv.} & \textbf{None} & \textbf{Full} & \textbf{None} & \textbf{Full} \\
\midrule
q20 & U & 10.3$\times$ & 80, 58$\times$ & 13{,}008 & 1{,}066, 1{,}035 \\
q4 & D,U & 64$\times$ & 70, 67$\times$ & 515 & 22, 21 \\
q9 & D,U & 11.3$\times$ & 89, 103$\times$ & 14{,}793 & 40, 18 \\
q3 & U & 10.2$\times$ & 10.8, 10.5$\times$ & 31 & 16, 21 \\
q16 & D & 36$\times$ & 43, 46$\times$ & 522 & 415, 578 \\
q8 & U & 19.0$\times$ & 18.1, 19.3$\times$ & 0.5 & 6.8, 6.7 \\
q7 & D & 262$\times$ & 252, 273$\times$ & 0.3 & 0.1, 0.4 \\
q15 & D & 30$\times$ & 30, 30$\times$ & 3.2 & 3.2, 3.4 \\
q23 & U & 15.1$\times$ & 13.3, 11.6$\times$ & 16{,}349 & 13{,}304, 14{,}955 \\
q17 & D & 9.2$\times$ & 15.1, 14.3$\times$ & 168 & 129, 154 \\
\midrule
Geomean & & 23.7$\times$ & 37.6$\times$ & & \\
\bottomrule
\end{tabular}
\end{table}

\section{Latency at Commit}
\label{app:latency}
We ran q9 and q20 on the reference cluster at a fixed rate, half of stock Flink's maximum sustainable throughput, so that both systems run below saturation. Each job writes to Kafka in transactions that commit with its checkpoints. Following Karimov et al.~\cite{karimov2018benchmarking}, we measure event-time latency as an exactly-once consumer sees it: from the event that triggers a result to the commit of the checkpoint that makes it visible~\cite{flink2018exactlyonce}, recorded by a read-committed consumer. We measured latency at Nexmark's 30-second interval, then searched for the shortest interval each job sustains (10-minute probes: no failed checkpoint, every checkpoint within the interval, input kept up with) and measured latency there. CPU per event includes the checkpoints and the Kafka transactions, which both systems pay (Table~\ref{tab:latency}).

\begin{table}[h]
\caption{Exactly-once latency at commit on q9 and q20 (geometric mean, with the range over the two queries in parentheses; CPU per event as a range).}
\label{tab:latency}
\footnotesize
\setlength{\tabcolsep}{3pt}
\begin{tabular}{lrrrr}
\toprule
& \multicolumn{2}{c}{\textbf{30-s interval}} & \multicolumn{2}{c}{\textbf{Shortest sustained interval}} \\
\cmidrule(lr){2-3} \cmidrule(lr){4-5}
& \textbf{p50 latency} & \textbf{CPU/event} & \textbf{Interval} & \textbf{p50 latency} \\
\midrule
Stock Flink & 22.9\,s & 35--43\,$\mu$s & 15\,s & 13.1\,s \\
SLIM, attempt 1 & 15.7\,s & 6--7\,$\mu$s & 3.4\,s (1.5--7.5) & 3.0\,s \\
SLIM, attempt 2 & 15.7\,s & 5--7\,$\mu$s & 2.7\,s (1.5--5) & 2.6\,s \\
\bottomrule
\end{tabular}
\end{table}

Over two hours at the same rates, stock Flink falls behind on both queries: it reaches 91\% of the input rate (90{,}500 of 99{,}000 and 121{,}300 of 134{,}000 events per second), its state grows to 132 and 110\,GB, and its p99 latency to 594 and 807\,s; its q20 run ends after 1\,h 57\,min, when its checkpoints fill the cluster's storage. SLIM's jobs keep the rate on 0.5 and 0.9 cores, with at most 0.3 and 7.1\,GB of state and a p99 latency of 31 and 32\,s, about one checkpoint interval.

\section{Further Theory}
\label{app:theory}

\paragraph{Notes on Theorem~\ref{thm:stop}.}
The proof takes four properties of Flink's runtime as premises, those Table~\ref{tab:rests} lists as trusted: channels deliver in order; a checkpoint's barriers cut every channel consistently, so its state reflects a prefix of every split; a restore, at any parallelism, resumes from that cut; and the sink commits exactly once, at checkpoints. A guard upstream on the record's path may use its own watermark, which is at least the evicting operator's $W$. A record $a$ of split $j$ is \emph{late for} a window $\omega$ that contains it if $W_j$ has passed the end of $\omega$ just before $a$ arrives. The operator's watermark $W \le W_j$ may or may not have passed it then, depending on the merge, so stock Flink may count $a$ or drop it; on a stream in $D_\delta$ no record is late for any window. A job that emits a key's output only when the key closes commits no row for an open key, so part~(a) compares it on closed keys only; no committed row is ever wrong. A job that updates a window after it fired, or closes windows when no input arrives for a while, produces outputs no merge produces, so both are excluded. Standard and perturbed Nexmark streams lie in $D_\delta$, so on them watermark and batch semantics coincide.

\begin{lemma}[Deterministic lateness]
\label{lem:lateness}
(a)~A record that is not late for a window $\omega$ is added to $\omega$ under every merge. (b)~On a stream in $D_\delta$, every merge gives the same output, which equals the batch semantics. (c)~A job that drops a record exactly at the windows it is late for produces an admissible output that depends only on the splits, not on scheduling, failures, restores or parallelism, provided it checkpoints each $W_j$ with its split's position. (d)~A job that stops at the first record outside $I$, and evicts a key only once $W$ passes its closing time, commits up to the stop the output of some merge, and of every merge on $D_\delta$.
\end{lemma}

\begin{proof}[Proof sketch]
(a)~Channels are FIFO, and every watermark on $a$'s path was generated from records of split $j$ before $a$, so $W \le W_j$, which has not passed the end of $\omega$, when $a$ arrives. (b)~follows from (a): on $D_\delta$ no record is late for any window. (c)~In the merge that always delivers next from the split with the smallest $W_j$, the operator's watermark equals $W_j$ when a record of split $j$ arrives, so a window has fired exactly when the record is late for it; the windows' contents are then fixed by the splits, and only commit times vary. (d)~Every other operator applies batch semantics and drops nothing; a record the guard admits lies at or ahead of $W$, so if its operator has evicted its key, $W$ and hence the record have passed the key's closing time, and the record cannot change the key's output. So up to the first violation the job's output is that of some merge, and of every merge on $D_\delta$; the exactly-once sink commits only at checkpoints, each covering a prefix of every split.
\end{proof}

\paragraph{Proof Sketch of Proposition~\ref{prop:live}.}
Under guarded $D_\delta$, a key is dead, and indistinguishable from an unseen key, once the watermark passes its closing time, which lies $\ell_i$ after its first record; the watermark trails the newest event time by at most $h$. An item of type $i$ is therefore live for its closing delay plus at most $h$ seconds of event time, $\ell_i + h$ in expectation, and by Little's law, which needs only stationary arrivals and the mean of that time, the expected number of live items in steady state is at most $\lambda_i(\ell_i + h)$, each charged $H_i + b_i$ bits. This bounds an expectation, not the state at every instant: a burst or a stalled split raises the live state above it for a while. With the peak arrival rate over any interval of $\ell_{\max} + h$ seconds and the largest closing delay $\ell_{\max}$ in place of the means, the same argument bounds the live items at every instant, by $\lambda_{\max}(\ell_{\max} + h)$, as long as the watermark lag stays within $h$. Each split's watermark position adds $\log_2 T$ bits.

\begin{proposition}[Rescaling]
\label{prop:rescale}
If the job is key-partitioned, so that each key's output depends only on that key's state and records, every entry of the job's keyed state depends only on keys of its own key group, and every non-keyed state is the identity $\iota$ at every checkpoint barrier or is merged by an idempotent and commutative operation, then restoring a checkpoint at any parallelism restores every key's state unchanged, so on every merge of the remaining input the job produces the output it would produce without the restore.
\end{proposition}

\begin{proof}
Flink's keyed state is a product over key groups, and rescaling reassigns whole key groups to subtasks. Each key's state therefore moves unchanged, non-keyed state carries no information or merges to the same value, and by key-partitioning each key's output depends only on its own state and records.
\end{proof}

\paragraph{Proof Sketch of Theorem~\ref{thm:stop}.}
Let a guard set aside each violating record before the record changes any state, and let $x'$ be the admitted input, the input without the records set aside. The watermarks, however, are those of the full input: the source generates them before any keyed guard sees a record. A late record set aside lies behind its operator's watermark $W \le W_j$, so it never raised its split's largest event time; a repeated key set aside may have, if its event time was the largest so far. The job's run on the input therefore equals its run on $x'$ under the input's watermarks, in which no record violates the invariant: after the repeats of a key are set aside, the keys of $x'$ are unique, and every admitted record lies at or ahead of $W$. Part~(d) of Lemma~\ref{lem:lateness}, which covers the job that stops, therefore applies to $x'$ under the input's watermarks, with no stop. Outside windows, eviction still removes only keys whose closing time $W$ has passed, so the output is the batch answer on $x'$. A window drops a record of $x'$ that a set-aside record's watermark made late, as Flink would, so the output is admissible, and unique if $x'$ lies in $D_\delta$ under the input's watermarks. The condition fails if a summary absorbs a record before its guard sees it, for example when a pre-aggregation before the shuffle merges the record and the guard runs after the shuffle.

\paragraph{Eviction and the Output Contract.}
For keep-last queries, eviction also needs the sink's semantics: the job may forget a key's last bid only because the sink is an upsert table keyed by bidder and auction, which the briefs state; a Stage~3 that must be able to retract every row keeps every key.

\begin{proposition}[Which invariant to guard]
\label{prop:sep}
For keep-last-by-event-time over $m$ keys and $T$ distinct timestamps, the state needed is $\Theta(m \log T)$ without invariants, $0$ under trusted per-key monotonicity, $\Theta(m \log T)$ under guarded per-key monotonicity, and $\Theta(\lambda (\ell + h) \log T) + P \log T$ under guarded $D_\delta$.
\end{proposition}

\paragraph{Proof Sketch of Proposition~\ref{prop:sep}.}
Take prefixes with different last-timestamp functions $f, g$ on the $m$ keys. A record $(k, t)$ with $t$ between $f(k)$ and $g(k)$ updates the output of one but not the other, or, under guarded per-key monotonicity, raises the violation signal in exactly one of them; so all $T^m$ functions are distinguishable. Under trusted monotonicity, every record is newer than its key's last one and needs no comparison. Under $D_\delta$, keys whose last timestamp is at or below the watermark are equivalent to unseen keys, so only the live keys' timestamps count.

\paragraph{Guard Costs and Allowed Lateness.}
\label{app:guards}
A record with a far-future event time passes the bounded-disorder guard, which bounds lateness, not lead, yet advances the watermark: later valid records then fall behind it and are set aside, for windows and other operators alike, as Flink's windows drop them.

A guard has state of its own. Let $S_t$ be the bound when the invariant is trusted and $S_g$ the state of the smallest monitor that detects its first violation. The guarded bound lies between $\max(S_t, S_g)$ and $S_t + S_g$. The cost of a guard therefore depends on the invariant: bounded disorder needs only a comparison with the operator's watermark; uniqueness needs the set of keys seen, which is free in a join on that key while the join holds it (an evicted key's identifier stays in the set), and otherwise $O(\log n)$ bits for dense increasing identifiers, or $m(\log_2(R/m) + 1.44)$ bits for $m$ hashed identifiers in a range $R$; a per-key monotone timestamp needs a timestamp per key.

The bounded-disorder guard checks less than $D_\delta$, and that is enough. A non-windowed time-closable operator evicts a closed key once the watermark $W$ passes $e_k$, and its guard fires only on a record behind $W$ (with no allowed lateness, $L = 0$), where the key may already be gone; a record between $W$ and its split's watermark $W_j$ passes. Such a record is late for a window only under some merges, under which stock Flink too may count or drop it. Outside windows, it either finds its key still kept or, past the key's closing time, cannot change the key's output. Theorem~\ref{thm:stop} is stated for this guard.

How late a record may arrive is the user's choice. Flink and Beam already let a window keep its state for an \emph{allowed lateness} after the watermark passes its end, and accept records until then~\cite{akidau2015dataflow}. A bespoke job offers the same knob for every operator: with allowed lateness $L$, it evicts a key once the watermark passes $e_k + L$, and its guard fires only on a record behind $W - L$. Windows keep the query's own delay, so they fire when stock Flink's do, and other operators still emit on arrival; only eviction waits. The price is live state: by Proposition~\ref{prop:live}, every item is kept $L$ longer, so the state grows linearly in $L$ and stays constant in the length of the stream, while stock Flink's grows with everything the query has seen. On a steady stream whose stock plan keeps every item, the job therefore keeps about $(\ell + h + L)/t$ of stock Flink's state once the query has run for $t$ seconds of event time: with an allowed lateness of an hour, about a tenth of a percent after a month. At $L = \infty$, the job keeps the generic state. Except in Figure~\ref{fig:lateness}, we evaluate $L = 0$, the query's own watermark delay.

\paragraph{Closing-Time Templates.}
\label{app:closing}
Each closing-time template of Table~\ref{tab:grammar} gives every key $k$ a closing time $e_k$, and says that no record of $k$ arrives once its split's watermark has reached $e_k$: for every record $r$ of $k$, $W_j(r) < e_k$, where $W_j(r)$ is the largest event time seen earlier in $r$'s partition $j$ minus the watermark delay $\delta$, the same per-split watermark as for bounded disorder. All times are event times in milliseconds; no processing time enters. A bound $B$ is a time field of a record (such as an auction's \texttt{expires}), a duration the user declares with the query (as allowed lateness, added to the record's event time), or a field plus such a duration; a constant read off the samples is a grammar error, and so is a bound of zero. For \texttt{referential\_bound}, $e_p$ is $B$ read from the parent's first record, and every child must arrive before its split's watermark reaches it. A child that arrives first waits for its parent; only under a user-declared duration may it be dropped, once the watermark passes the child's event time plus $B$, and the guard then fires at its parent if that arrives later. For \texttt{clustered\_arrival}, $e_k$ is the smallest bound the key's records give, a declared duration counting from the key's earliest event time. For \texttt{punctuation}, $e_k$ is the first closing record's event time, or its bound (for an auction, its expiry); the job may evict the key only once its operator's watermark $W \le W_j$ reaches $e_k$, since records of the key from other partitions may still be in flight until then, and without a bound nothing of the key may follow the closing record in its partition. In every case the guard compares the operator's watermark with $e_k$ at each record of a retired key, before the record changes any state, and tells such a record from the first record of a new key by the exact set of keys it has retired. The profiler confirms a closing-time invariant only if it holds on the samples and some sample spans at least ten times $\delta$ plus the bound's extent, so that a violation could be seen at all.

\section{Limitations}
\label{app:limits}
The pipeline's checks are only as good as its samples and its fault-injected streams. The profiler confirms an invariant whenever the samples contain no violation of it, and a guard is tested only at the magnitudes of its streams. The checks reach only the invariants a job declares; an assumption it does not declare, such as closing windows on an idle input, is caught only if a test exercises it, as the pause test does. A job could also rely on a property it did not declare, for instance after the user rejects an invariant the data still satisfy; breaking every grammar property the data satisfy, declared or not, would test this. Nexmark's queries are public and may appear in the model's training data; our evidence on unseen queries rests on the taxi queries we wrote.

Most SLIM jobs finish the measured events in seconds, so their measured cost includes their restore but few periodic checkpoints, which Appendix~\ref{app:latency} measures separately. The taxi queries t1--t3 are replayed in event-time order, so bounded disorder holds there by construction; replayed in drop-off order, the trace's real arrival order, a larger allowed lateness makes violations of bounded disorder rarer at the cost of live state (Section~\ref{sec:guards}, Figure~\ref{fig:lateness}). A guard on how far a record may run \emph{ahead}, checked in the source before the watermark is generated, would set a far-future record aside before it advances the watermark; such a guard, a stop on a burst of violations and recovering in place are future work.

\begin{acks}
LLMs were used in writing and editing this paper and in developing its software and running its experiments. The ideas, the method and the claims are the authors', who take full responsibility for the content.
\end{acks}

\end{document}